\documentclass[trackchanges, twocolumn]{aastex702}

\usepackage{multirow}

\def\hdid{HD~79872}
\def\arcsec{$^{\prime\prime}$ }

\def\apjl{ApJ}%
\def\apjs{ApJS}%
\def\ao{Appl.~Opt.}%
\def\aap{A\&A}%
\begin{document}

\title{A Newfound Hierarchical Triple as a Laboratory for Lithium Preservation in the Lithium Dip \footnote{This paper includes data taken at Gemini Observatory and McDonald Observatory of The University of Texas at Austin.}}

\author[0009-0001-2122-8026]{Aleksandra Winkler}
\affiliation{Department of Physics and Astronomy, University of Utah, Salt Lake City, UT 84112, USA}
\email[show]{aleksandra.t.winkler@gmail.com} 

\author[orcid=0000-0002-0900-6076]{Catherine Manea}
\altaffiliation{NSF Astronomy \& Astrophysics Postdoctoral Fellow}
\affiliation{Department of Physics and Astronomy, University of Utah, Salt Lake City, UT 84112, USA}
\email[show]{catherinemanea@gmail.com}  

\author[0000-0001-6761-9359]{Gail Zasowski}
\affiliation{Department of Physics and Astronomy, University of Utah, Salt Lake City, UT 84112, USA}
\email[]{u0948422@gcloud.utah.edu}  

\author[0009-0006-3217-8796]{Evan Kerr}
\affiliation{Department of Physics and Astronomy, University of Utah, Salt Lake City, UT 84112, USA}
\email[]{evan.kerr@utah.edu} 

\author[0009-0008-5005-410X]{Ellie Mebius}
\affiliation{Department of Physics and Astronomy, University of Utah, Salt Lake City, UT 84112, USA}
\email[]{u1433114@utah.edu}  

\author[0000-0001-6320-2230]{Tobin Wainer}
\affiliation{Space Telescope Science Institute, Baltimore, MD 21218, USA}
\email{twainer@stsci.edu}

\begin{abstract}
In this Letter, we report the discovery of a short-period, low-mass companion to a F-type main sequence star, which is itself part of an equal-mass wide binary system. The wide binary pair is notable in its chemistry, in which lithium differs between the stars by 0.61~dex, despite an average abundance difference of $\sim$0.02~dex across $26$ measured elements. We use the Li-rich star's RV variability, spectroscopic indicators of chromospheric activity, time-series photometry, and spectral energy distributions to argue that a low-mass ($M \sin{i} \approx 0.1$~M$_\odot$), short-period ($P \approx 3.02$~d) companion is suppressing surface mixing in the more massive primary and thus preserving its primordial lithium. This hierarchical triple system serves as a unique example of the potential interplay between stellar multiplicity and surface chemical evolution.
\end{abstract}

\keywords{\uat{Stellar abundances}{1577}, \uat{Close binary stars}{254}, \uat{Wide binary stars}{1801}, \uat{Lithium stars}{927}}

\section{Introduction}
\label{sec:intro}

Wide binary stars --- those with separations of hundreds to thousands of AU --- are invaluable laboratories for a large and varied suite of astrophysical questions. These applications range from constraints on dark matter subhalo density \citep[e.g.,][]{Ramirez_2023_dmwbs,Shariat_2025_wbs} to the calibration of chemical and age indicators in complex spectra \citep[e.g.,][]{Zhang2023, Behmard2025, Rothermich2026, Phillips2026}, and (most relevant for this work), from the chemical homogeneity of star-forming cores to the evolution of surface chemistry over a stellar lifetime. Wide binary components are co-natal \citep[e.g.,][]{Hawkins2021} and typically chemically homogeneous \citep[e.g.,][]{Hawkins2020, Yong2023}, experiencing independent evolution unaffected by their membership in the binary. Thus, comparing chemical abundances between wide binary components can isolate the effects of mass, rotation, and stellar evolution from differences in age or birth composition.

Equal-mass wide binaries further reduce temperature-related abundance differences and systematics. One particular example is characterizing the so-called ``lithium dip'' (\citealp{Wallerstein1965, Boesgaard1986, Hobbs1986, Boesgaard1987, Hobbs1988, Charbonnel1992, Soderblom1993b, Balachandran1995, Burkhart2000, Pasquini2001, Steinhauer2004, Boesgaard2016, Dumont2021, Wang2024, Sun2025_Lithium}), which refers to a narrow range of effective temperature (6200K $\lesssim \rm T_{eff} \lesssim$ 6800K) near the Kraft break \citep[e.g.,][]{Kraft1965} where main sequence stars exhibit strong lithium depletion, a temperature-sensitive element that is destroyed at $\sim$2.5 × 10$^6$ K. In this temperature regime, differential rotation induced by angular momentum loss at the stellar surface efficiently drags lithium down into hotter inner layers where it is destroyed, although the picture remains incomplete (see the review in \citealp{Charbonnel2026}).  

In this Letter, we focus on one such equal-mass wide binary in the lithium dip that, contrary to expectations, differ in lithium abundance by nearly a factor of four. \hdid\footnote{This system was identified as a double star at least as early as the 1820s \citep[with the ID STF~1332;][]{Struve_1837_doublestars,Lewis_1906_struve} and recently fit with an eccentric orbit with a period of several thousand years \citep{Izmailov_2019_orbits,Izmailov_2025_orbits,Janakiraman_2025_doublestars}.} comprises a pair of bright ($G=7.8$ and 8.1) F-type dwarf stars at a distance of $\sim$74.5~pc, separated by 5.8$^{\prime\prime}$ ($\sim$432~AU). In addition to the lithium anomaly, and despite having near-identical distances and proper motions, the two stars have very different radial velocities (RVs); the more massive, lithium-normal star (hereafter Star~A) has a stable $\rm RV \sim 20$~km~s$^{-1}$, while the RV of the lithium-enhanced star (hereafter Star~B) varies by tens of km~s$^{-1}$. 

Here, we interpret these and other observations as evidence that \hdid\; is actually a hierarchical triple system, positioned as an unusually clean environment for exploring the impact that tidal and rotational effects of a close companion can have on the surface mixing and visible chemistry of their partner star. In Section~\ref{sec:data} we describe the photometric and spectroscopic data used in this study, and in Section~\ref{sec:orbit} we present our orbital calculations and their implications. We summarize and conclude in Section~\ref{sec:discussion}.

\section{Data and Stellar Properties}
\label{sec:data}

\begin{figure*}
    \centering
    \includegraphics[width=\linewidth]{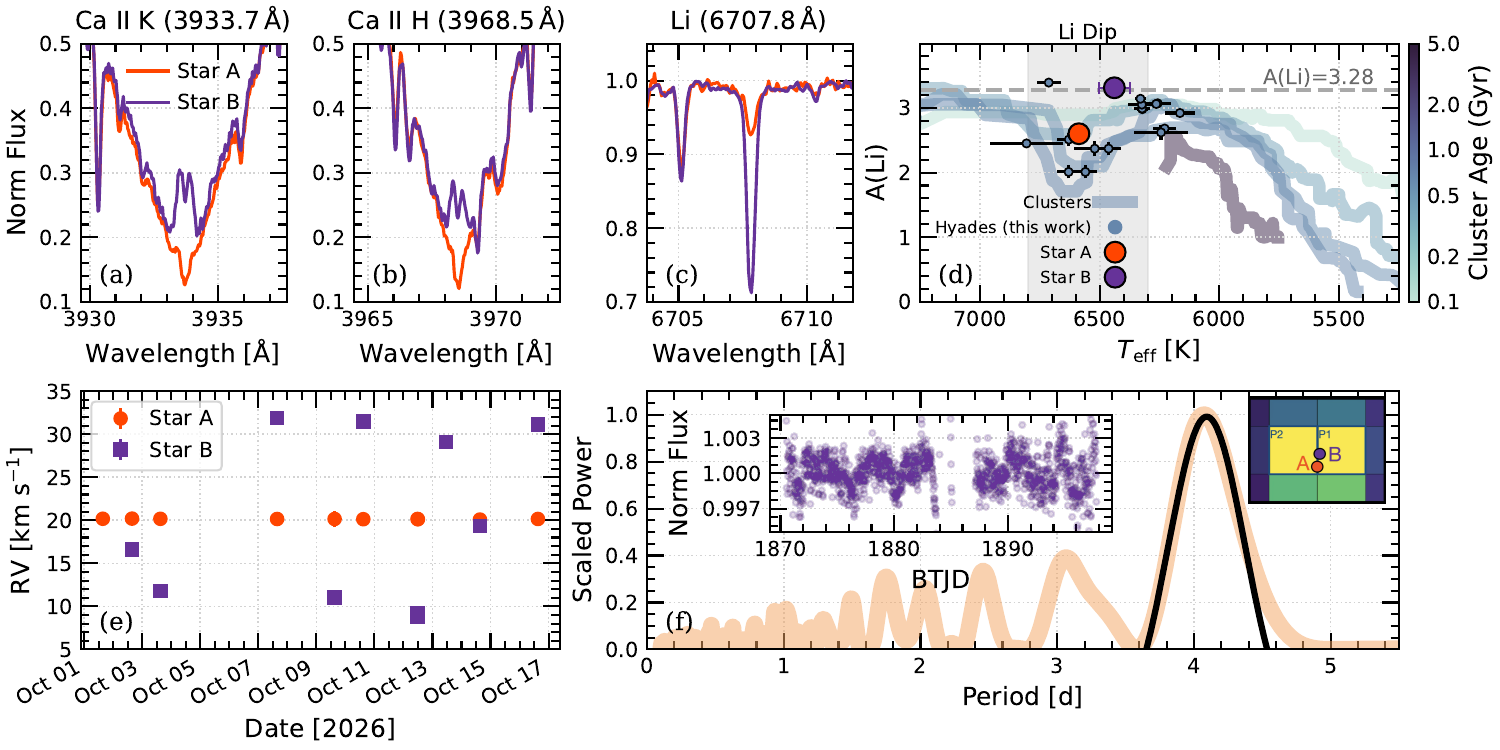}
    \caption{
    Top left: Comparison between the co-added, RV-corrected Tull spectra for Stars~A and B, highlighting the Ca~II~H\&K lines (panels a--b) and the $\lambda$6708$\rm \AA$~lithium feature (panel c).
    Top right, panel d: Stars~A and B in the $T_{\rm eff}$--A(Li) plane. Also plotted are the distributions for several open clusters, showing the Li~dip in stars with $T_{\rm eff} \sim 6200-6800$~K (Section~\ref{sec:intro}).
    Bottom left, panel e: RVs over time for Stars A and B.
    Bottom right, panel f: TESS lightcurve (purple) and resulting power spectrum (peach) of Pixel 1.
    }
    \label{fig:data}
\end{figure*}

\subsection{Data Reduction and Radial Velocities}
\label{sec:data_rvs}
Spectra for both wide binary components were taken with Gemini-N's MAROON-X spectrograph \citep[R$\sim$85,000, 500nm~\textless~$\lambda$~\textless~920nm,][]{MAROON-X} and the Tull Spectrograph \citep[R$\sim$60,000, 365nm~\textless~$\lambda$~\textless~1050nm,][]{Tull1995} on McDonald Observatory's 2.7~m Harlan J. Smith Telescope, first in January 2025 and again over a half-month period in October 2026.

\underline{\it Tull}: The original spectra that revealed the lithium difference in this binary were taken on January~7, 2025. Follow-up spectra were taken over the two nights of October 12--13, 2026. Data were reduced using the Tull Coud\'{e} Spectrograph Data Reduction Pipeline (\texttt{TSDRP}\footnote{\url{https://github.com/grzeimann/TSDRP}}), which performs standard reduction steps. Additionally, \texttt{TSDRP} provides deblazing, continuum normalization, and order combination. Radial velocities (RVs) were determined for each spectrum using \texttt{iSpec}, where individual exposures were cross-correlated with the \citet{Wallace2011} Solar Atlas to determine the RV and then shifted to rest air wavelengths. Finally, individual exposures of the same object were coadded by spline interpolating fluxes onto a shared wavelength grid and summing them together, weighing each flux array by the average SNR of the subexposure.

\underline{\it MAROON-X}: Seven (eight) epochs of Star~B (Star~A) were taken in queue observing mode between October~1 and October~16, 2026 as part of GN-2026B-FT-104. Spectra were reduced with the DRAGONS \citep{Labrie2019} MAROON-X Data Reduction Package following the steps detailed in the tutorial\footnote{\url{https://maroonxdr.readthedocs.io/latest/tutorials/MAROONXDR_Tutorial/index.html}}, which returns order-by-order 1-dimensional spectra. Each order was then RV-corrected using \texttt{iSpec} as above. The final RV (RV uncertainty) of each exposure was taken as the median (standard deviation) across all orders. We measured an average instrumental RV offset of 1 km s$^{-1}$ between MAROON-X and the Tull. We subtract this offset from all Tull RVs.

Final RVs (including the 1 km s$^{-1}$ subtraction from the Tull values)  are presented in Table~\ref{tab:rv}, and the 2026 values are plotted in Figure~\ref{fig:data}(e).

\begin{deluxetable}{llcc}
\tablecaption{Barycentric radial velocities of HD 79872 A and B\label{tab:rv}.}
\tablehead{\colhead{Date} & \colhead{Time (UT)} & \colhead{Instrument} & \colhead{RV (km\,s$^{-1}$)\tablenotemark{a}}}
\startdata
\multicolumn{4}{c}{HD 79872 A (Li-normal)} \\
\hline
2025-01-07\tablenotemark{b} & 10:08:00 & Tull Coud\'e / HJST & $19.61 \pm 0.26$ \\
2026-10-01 & 15:26:59 & MAROON-X / Gemini-N & $20.18 \pm 0.62$ \\
2026-10-02 & 15:36:25 & MAROON-X / Gemini-N & $20.20 \pm 0.74$ \\
2026-10-03 & 15:04:02 & MAROON-X / Gemini-N & $20.17 \pm 0.74$ \\
2026-10-07 & 15:32:51 & MAROON-X / Gemini-N & $20.15 \pm 0.70$ \\
2026-10-09 & 15:05:51 & MAROON-X / Gemini-N & $20.16 \pm 0.95$ \\
2026-10-10 & 14:48:56 & MAROON-X / Gemini-N & $20.13 \pm 0.83$ \\
2026-10-12 & 11:40:52 & Tull Coud\'e / HJST & $21.16 \pm 0.26$ \\
2026-10-12 & 11:57:01 & Tull Coud\'e / HJST & $21.12 \pm 0.26$ \\
2026-10-14 & 15:15:03 & MAROON-X / Gemini-N & $20.09 \pm 0.50$ \\
2026-10-16 & 15:11:04 & MAROON-X / Gemini-N & $20.16 \pm 0.43$ \\
\hline
\multicolumn{4}{c}{HD 79872 B (Li-rich)} \\
\hline
2025-01-07\tablenotemark{b} & 10:21:23 & Tull Coud\'e / HJST & $27.89 \pm 0.23$ \\
2026-10-02 & 15:40:58 & MAROON-X / Gemini-N & $16.62 \pm 0.60$ \\
2026-10-03 & 15:10:06 & MAROON-X / Gemini-N & $11.80 \pm 0.56$ \\
2026-10-07 & 15:36:12 & MAROON-X / Gemini-N & $31.89 \pm 0.50$ \\
2026-10-09 & 15:09:12 & MAROON-X / Gemini-N & $11.04 \pm 0.31$ \\
2026-10-10 & 14:52:19 & MAROON-X / Gemini-N & $31.50 \pm 0.36$ \\
2026-10-12 & 11:19:57 & Tull Coud\'e / HJST & $9.89 \pm 0.23$ \\
2026-10-12 & 11:25:17 & Tull Coud\'e / HJST & $9.77 \pm 0.24$ \\
2026-10-12 & 11:30:13 & Tull Coud\'e / HJST & $9.99 \pm 0.23$ \\
2026-10-12 & 11:35:14 & Tull Coud\'e / HJST & $10.04 \pm 0.23$ \\
2026-10-12 & 11:46:38 & Tull Coud\'e / HJST & $10.12 \pm 0.23$ \\
2026-10-12 & 11:51:36 & Tull Coud\'e / HJST & $10.14 \pm 0.23$ \\
2026-10-13 & 11:09:47 & Tull Coud\'e / HJST & $30.08 \pm 0.26$ \\
2026-10-14 & 15:20:17 & MAROON-X / Gemini-N & $19.34 \pm 0.67$ \\
2026-10-16 & 15:17:44 & MAROON-X / Gemini-N & $31.16 \pm 0.49$
\enddata
\tablenotetext{a}{An instrumental offset of 1 km s$^{-1}$ has been subtracted from all Tull RVs (Section \ref{sec:data_rvs}).}
\tablenotetext{b}{We exclude this epoch from our orbit fitting.}
\end{deluxetable}

\subsection{Stellar Parameters, Chemical Abundances, \& Chromospheric Activity}
\label{sec:data_spectra}
We determined high precision fundamental parameters and abundances in 27 elements (Li, C, O, Na, Mg, Al, Si, S, Ca, Sc, Ti, V, Cr, Mn, Fe, Ni, Co, Cu, Zn, Y, Zr, Ba, La, Ce, Nd, Eu, Dy) of \hdid\ through strictly line-by-line differential abundance analysis. This in essence follows the methodology of \citet{Yong2023}, with two modifications. First, rather than using the Sun as the differential reference for Star~A, we use HIP~63584, a Gaia Benchmark Star that was observed with the same spectrograph and setup ($T_{\rm eff}=6783$~K, $\log{g}=4.24$, and $\rm [Fe/H]=+0.16$; \citealp{Soubiran2024})\footnote{We note that analyzing differentially with respect to a Solar spectrum returns consistent, though less precise, results.}. After Star~A was analyzed differentially to HIP~63584, Star~B was analyzed differentially to A. 

The second departure from \citet{Yong2023} is that we use the Brussels Automatic Code for Characterizing High accUracy Spectra (BACCHUS; \citealp{Masseron_2016_bacchus,BAWLAS}), which performs differential analysis using synthesis rather than equivalent widths. We adopt the Gaia-ESO linelist \citep{Heiter2021} and apply the line selection of C.~Manea et al., submitted.
We also measured $v \sin{i}$ values from 10 unblended lines ($\lambda=$ 3838.53, 4002.08, 4263.14,  4526.90, 4751.06, 4947.57, 5085.45, 5519.57, 5537.76, 5644.04 \AA) in the Tull spectra of both stars using the method and code\footnote{\url{https://github.com/javiserna/vsini}} of \citet{Serna2021}. This approach requires an assumption of the spectral resolution ($R$) at the wavelength of each line, which we estimate by measuring the full-width half maxima of nearby Th-Ar emission lines used for wavelength calibration.

\begin{deluxetable}{ccch}[h]
\tablecaption{Spectroscopic Parameters for \hdid~AB. \label{tab:spec_data}}
\tablewidth{0pt}
\tablehead{
    \colhead{Quantity} & 
    \colhead{Star~A} & 
    \colhead{Star~B} &  
    \nocolhead{Internal Notes} 
}
\startdata
$T_{\rm eff}$ [K] & $6587\pm34$ & $6439\pm64$ \\
$\log{g}$ & $4.4\pm0.1$ & $4.5\pm0.1$ \\
$\rm [Fe/H]$ & $+0.16\pm0.01$ & $+0.14\pm0.01$ \\
$v \sin{i}$ [km~s$^{-1}$] & $10.0\pm 0.6$ & $7.5\pm 0.3$ \\
$S$-index (2026.9) & 0.18 $\pm$ 0.02 & 0.24 $\pm$ 0.02\\
$\log{R^\prime_{HK}}$ (2026.9) & -4.8$\pm$0.1 & -4.59$\pm$0.06 & \\
A(Li) & $2.7\pm0.2$ & $3.30\pm0.05$ & \\
A(C) & $8.35\pm0.03$ & $8.39\pm0.02$ \\
A(O) & $9.07\pm0.02$ & $9.06\pm0.03$ \\
A(Na) & $6.43\pm0.08$ & $6.46\pm0.09$ \\
A(Mg) & $7.70\pm0.06$ & $7.65\pm0.05$ \\
A(Al) & $6.59\pm0.02$ & $6.55\pm0.02$ \\
A(Si) & $7.67\pm0.04$ & $7.66\pm0.05$ \\
A(S) & $7.22\pm0.03$ & $7.19\pm0.03$ \\
A(Ca) & $6.54\pm0.02$ & $6.54\pm0.02$ \\
A(Sc) & $3.34\pm0.06$ & $3.30\pm0.05$ \\
A(Ti) & $5.00\pm0.03$ & $5.01\pm0.02$ \\
A(V) & $4.12\pm0.05$ & $4.12\pm0.04$ \\
A(Cr) & $5.73\pm0.04$ & $5.73\pm0.04$ \\
A(Mn) & $5.43\pm0.08$ & $5.44\pm0.08$ \\
A(Fe) & $7.61\pm0.01$ & $7.61\pm0.01$ \\
A(Ni) & $6.30\pm0.04$ & $6.34\pm0.04$ \\
A(Co) & $5.07\pm0.08$ & $5.05\pm0.07$ \\
A(Cu) & $4.07\pm0.05$ & $4.05\pm0.04$ \\
A(Zn) & $4.41\pm0.05$ & $4.41\pm0.05$ \\
A(Y) & $2.13\pm0.06$ & $2.09\pm0.07$ \\
A(Zr) & $2.74\pm0.05$ & $2.73\pm0.05$ \\ 
A(Ba) & $2.47\pm0.06$ & $2.48\pm0.06$\\
A(La) & $1.29\pm0.08$ & $1.32\pm0.08$ \\
A(Ce) & $1.64\pm0.04$ & $1.64\pm0.03$ \\
A(Nd) & $1.4\pm0.1$ & $1.4\pm0.1$ \\
A(Eu) & $0.77\pm0.04$ & $0.72\pm0.05$ \\
A(Dy) & $1.5\pm0.1$ & $1.46\pm0.1$ \\
\enddata
\end{deluxetable}

The effective temperatures, surface gravities, abundances, and other spectroscopic properties of Stars~A and B are given in Table~\ref{tab:spec_data}.
The $T_{\rm eff}$ values place both stars inside the lithium~dip \citep[6200--6800~K; e.g.,][and references herein]{Boesgaard1987}, with Star A having $\rm A(Li)=2.69\pm0.12$ and B with $\rm A(Li) = 3.30\pm0.03$ (Figure~\ref{fig:data}c), corresponding to a lithium difference of $\rm \Delta A(Li)=0.61\pm0.21$~dex (B--A). In Figure~\ref{fig:data}(d), we plot the two stars in the A(Li) versus $T_{\rm eff}$ plane and compare to open cluster data from \citet{Cummings_2017_lidip} and \citet{Bouvier_2018_lidip}.
This comparison highlights that the temperature range of the Li~dip varies not only with surface gravity \citep[e.g.,][]{Wang2024} but also the data and analysis methods used, which can introduce temperature offsets between analyses.

For example, when compared to \citet{Cummings_2017_lidip}, both components of \hdid\, lie within the deepest part of the lithium dip, but when compared to \citet{Bouvier_2018_lidip}, Star~B is closer to the cool edge. The most comparable sample in terms of analysis method is our own set of Hyades stars collected with the Tull spectrograph\footnote{These data were collected on Nov 10, 2026, and reduced and analyzed in the same way as the \hdid~spectra described in Sections~\ref{sec:data_rvs} and \ref{sec:data_spectra}.}, in which Star~A is consistent with the lithium levels expected for its $T_{\rm eff}$ and Star~B is less depleted than expected. However, regardless of the comparison sample, Star~B exhibits a lithium abundance consistent with the meteoritic value \citep[3.28;][]{Lodders_2009_meteorites} and inconsistent with the median trend in any open cluster.  If we assume that Star B has anomalous lithium and Star A reflects standard lithium evolution, then we can assume that the system is not older than the Hyades (625 Myr, e.g., \citealp{Martin2018}) given standard lithium depletion timescales in the dip.

Excluding lithium, the two stars exhibit a median $\Delta$[X/H] of $0.018\pm0.017$ dex across the measured elements, consistent with typical abundance differences among wide binaries \citep[e.g.,][]{Hawkins2020, Yong2023}.  This chemical homogeneity alone argues strongly against the planet engulfment scenario, which predicts associated refractory element differences \citep[e.g.,][]{Soares-Furtado, Oh_2018_planetaccretion}, as well as AGB mass transfer, which predicts associated slow neutron-capture process element differences \citep[e.g.,][]{Karakas2014}.

As shown in Figure~\ref{fig:data}(a,b), Star~B has clear emission in the Ca~II H\&K line cores. We measured the $S$-index for both stars following \citet{Vaughan_1978_sindex}, using Tull spectra reduced without continuum normalization and shifted to the rest frame. We calibrated these values to the Mount Wilson scale with 11 Hyades members observed on the same night, using their $S$-index values from \citet{Duncan1991}. Converting to $\log{R^\prime_{HK}}$ following \citet{Noyes1984}, using $B-V = 0.42$ and $0.43$ for Stars A and B \citep{Hog2000, ESA1997}, we find $\log{R^\prime_{HK}} = -4.83 \pm 0.10$ for Star~A and $-4.59 \pm 0.06$ for Star~B, which place Star~A among inactive and Star~B among active solar-type stars \citep{Henry1996}. Measured identically, Star~B's $S$-index is a factor of 1.44 higher than Star~A's.

To estimate Star~B's mass and radius, we searched for Star~B, specifically, in a range of catalogs and more generally, for stars with similar temperatures and metallicity in a range of observational and theoretical sources.
Both the TESS Input Catalog \citep[TIC;][]{Stassun_2019_tic} and the \citet{Anders_2022_sh} StarHorse catalog contain mass and radius estimates for Star~B. The TIC's values, 1.23~M$_\odot$ and 1.26~R$_\odot$, use parallaxes, $G$ magnitudes, and $(G_{\rm BP}-G_{\rm RP})$ colors from Gaia~DR2 \citep[Section~2.3 of][]{Stassun_2019_tic}. The StarHorse values, 1.11~M$_\odot$ and 1.3~R$_\odot$ (the latter inferred from the reported $\log{g}=4.255$), are based on Bayesian isochrone fitting to Gaia~EDR3 parallaxes combined with Pan-STARRS1, SkyMapper, 2MASS, and AllWISE photometry \citep{Anders_2022_sh}. We note that StarHorse reports a metallicity of $-0.25$, 0.39~dex lower than our spectroscopically-derived value, and both catalogs report a slightly cooler $T_{\rm eff}$ of 6281$\pm$124~K and 6312~K, respectively.
We also identified the dwarf stars from \citet{SilvaAguirre_2017_keplerdwarfs} with $T_{\rm eff}$ within 200~K of Star~B and $\rm [Fe/H] > 0$, which have Kepler asteroseismic masses and surface gravities with subsequent corrections by \citet{Compton_2018_keplerdwarfs}. These stars have a median mass of 1.37~M$_\odot$ and 1.59~R$_\odot$.

We inspected MIST isochrones\footnote{\url{https://mist.science/interp_isos.html}} \citep{Dotter_2016_MISTisochrones} for the system's metallicity across a wide range of plausible ages (100--700~Myr). The isochrones lie on top of each other and do not pass directly through the $T_{\rm eff}$ and $\log{g}$ values inferred from BACCHUS, but the median mass and radius of main-sequence points within 200~K of the BACCHUS $T_{\rm eff}$ is 1.29~M$_\odot$ and 1.27~R$_\odot$, respectively. We repeated this exercise with the Padova isochrones \citep{Bressan_2012_parsec,Marigo_2017_parseccolibri} of the same metallicity and ages and found similar results: 1.30~M$_\odot$ and 1.26~R$_\odot$. 
The values for Star~A given in Table~\ref{tab:spec_data} are found in this same way.

We perform the analyses in Section~\ref{sec:orbit} using the extremes of these mass/radius pairs for Star~B: 1.11~M$_\odot$/1.3~R$_\odot$ from StarHorse and 1.37~M$_\odot$/1.59~R$_\odot$ from Kepler analogs and isochrones. The qualitative conclusions do not change, regardless of which pair is used.

\subsection{Photometry and Rotation Period}
\label{sec:data_phot}

High-cadence time-series data can be used to determine stellar rotation periods of stars with starspots \citep[e.g.,][]{Galilei1613, McQuillan2013}. We turned to TESS \citep{Ricker_2014_tess} as the most promising source of such data for \hdid\, as the stars are too bright for other high-cadence time-series surveys. The large TESS pixels ($21^{\prime\prime} \times 21^{\prime\prime}$) and the small separation of Stars~A and B introduced some challenges. These coordinates were only observed for a single TESS Sector, and unluckily, the light from Stars~A and B appears distributed --- to different degrees --- across two pixels (P1 and P2 for the rest of this section). As shown in the inset to the power spectrum in Figure~\ref{fig:data}(f), Star~A lies nearly on the boundary between the pixels, and Star~B is just inside the edge of P1. 

We first used \texttt{lightkurve} to download the SPOC 2-min-cadence light curve within 5\arcsec of Star~B \citep{lightkurve_2018,Caldwell_2020_spoc}. However, this observation was tagged with the TIC~ID of Star~A, and given the concerns about coordinates and pixel placement, we also used \texttt{elk} \citep{Wainer_2023_elk} to directly generate corrected light curves for P1 and P2. We then compared both the light curves and their Lomb-Scargle periodograms \citep{Lomb_1976_lsp,Scargle_1982_lsp} as calculated with the \texttt{astropy} \texttt{LombScargle} package. The \texttt{elk}~P2 lightcurve is nearly identical to that of the SPOC one, consistent with that curve's association with Star~A's TIC~ID and Star~A's greater proximity to P2; both also have a strong power spectrum peak at $P \sim 3.2$~days. The \texttt{elk} lightcurve of P1, on the other hand, in which Star~B lies, has a weak power spectrum peak at the same period as P2, but a much stronger one at a longer period of $P \sim 4.1$~days. To further isolate Star~B's signal, we subtracted the P2 time-series photometry from that of P1, and indeed, the resulting periodogram retains the dominant $P \sim 4.1$~day peak and nearly loses the $P \sim 3.2$~day signal. 

Thus, we take the \texttt{elk} lightcurve for P1, and the difference light curve between P1 and P2, as representative of the {\it variability} of Star~B (but not the absolute or even relative mean flux). A Gaussian fit to the single dominant peak identifies a centroid of 4.07$\pm$0.002~days, and a peak $\sigma$ of 0.28~days. If we assume the modulation is due to starspots on the stellar surface, this provides a rotation period of $P_{\rm rot} = 4.07$~days.

We also collected single-epoch UV, optical, and IR photometry from the literature for both wide binary stars, including GALEX far- and near-UV \citep{Morrissey_2007_galex}\footnote{These stars are unresolved in GALEX, so given their equal mass, we split the observed flux in two and assigned half to each star.}; $B$ and $V$ from UCAC-4 \citep{Zacharias_2013_ucac4}; $G$, $G_{BP}$, $G_{RP}$, and XP spectrophotometry from Gaia~DR3 \citep{GaiaCollab_2023_dr3}; 2MASS {\it JHK$_s$} \citep{Skrutskie_06_2mass}, and all four bands of AllWISE \citep{Wright_10_WISE,Cutri_2013_allwise}. These are shown in the left panel of Figure~\ref{fig:results}, along with the BOSZ model\footnote{\url{https://archive.stsci.edu/hlsp/bosz}} \citep{Meszaros_2024_bosz} for Star~B's stellar parameters derived in Section~\ref{sec:data_spectra}. 

\section{A Low-Mass Companion in a Small Circular Orbit}
\label{sec:orbit}

We fit orbital scenarios to Star~B's RVs (Table \ref{tab:rv}) using two packages: \texttt{The Joker} \citep{PriceWhelan_2017_joker} and \texttt{periapsis} \citep{periapsis}, including both pairs of mass/radius choices from Section~\ref{sec:data_spectra}. These fits return consistent results, shown in Table~\ref{tab:wb74c_results}, of a low-mass companion ($M_C \sin{i} \sim 0.1$~M$_\odot$) in a near-circular ($e \sim 0.005$) orbit with a period of $\sim$3~days. 

For \texttt{The Joker}, we place a uniform prior on the period of $P=[1,15]$~d and Gaussian priors on the velocity semi-amplitude and systemic velocity with widths of $\sigma_{K,0}=30$~km~s$^{-1}$ and $\sigma_v=100$~km~s$^{-1}$, respectively, following \texttt{The Joker}'s recommendation. We drew $2 \times10^6$ Monte Carlo samples from the prior and applied \texttt{The Joker}'s rejection sampling algorithm, keeping up to 2000 posterior samples. To constrain the mass function $f(M)$ we use:
\begin{equation}
f(M) = \frac{(M_C \sin i)^3}{(M_B + M_C)^2} = \frac{P K^3}{2\pi G}
\end{equation}
where $M_B$ is the mass of Star B, $M_C$ is the companion mass, and $i$ is the inclination. Because $i$ cannot be measured directly from our radial velocities alone, we estimate it from the rotational velocity $v_B\sin i$, rotation period $P_{rot}$, and radius $R_B$:
\begin{equation}
\label{eq:sini}
\sin i = \frac{P_{rot}}{2\pi R_B}v_B \sin i
\end{equation}
With fixed parameters $M_B = 1.11$$M_\odot$ ($1.37$$M_\odot$) and $R_B=1.30$ $R_\odot$ ($1.59$ $R_\odot$), we calculated uncertainties from the posteriors, {$v_B \sin i$}, and $P_{rot}$ onto the companion mass $M_C$ with Monte Carlo sampling.

For \texttt{periapsis}, we tested both the \texttt{MCMCFitter} and \texttt{UltranestLinearFitter} routines, which employ \texttt{emcee} \citep{ForemanMackey_2013_emcee} and \texttt{ultranest} \citep{Buchner_2021_ultranest}, respectively, to sample the likelihood space. In both cases, we adopted uniform priors on $P=[10^{-3},5\times10^{-2}]$~yr and $e=[0,0.9]$, and a fixed prior on $M_B = 1.1$~M$_\odot$ or 1.37~M$_\odot$ (Section~\ref{sec:data_spectra}). For the MCMC fit, we also included a uniform prior on $K$ (the semi-amplitude of Star~B's RV variations) of $[5,15]$~km~s$^{-1}$ and on $\gamma$ (the systemic velocity of the AB wide binary pair) of $[15,25]$~km~s$^{-1}$, based on Star~A's near-constant RV. We used 100 walkers for 7500 steps. For UltraNest, we required a minimum ESS of 1200. 
The routines returned results identical within the uncertainties, so for simplicity, we use only the Ultranest results below.

\begin{figure*}
    \centering
    \includegraphics[width=0.6\linewidth]{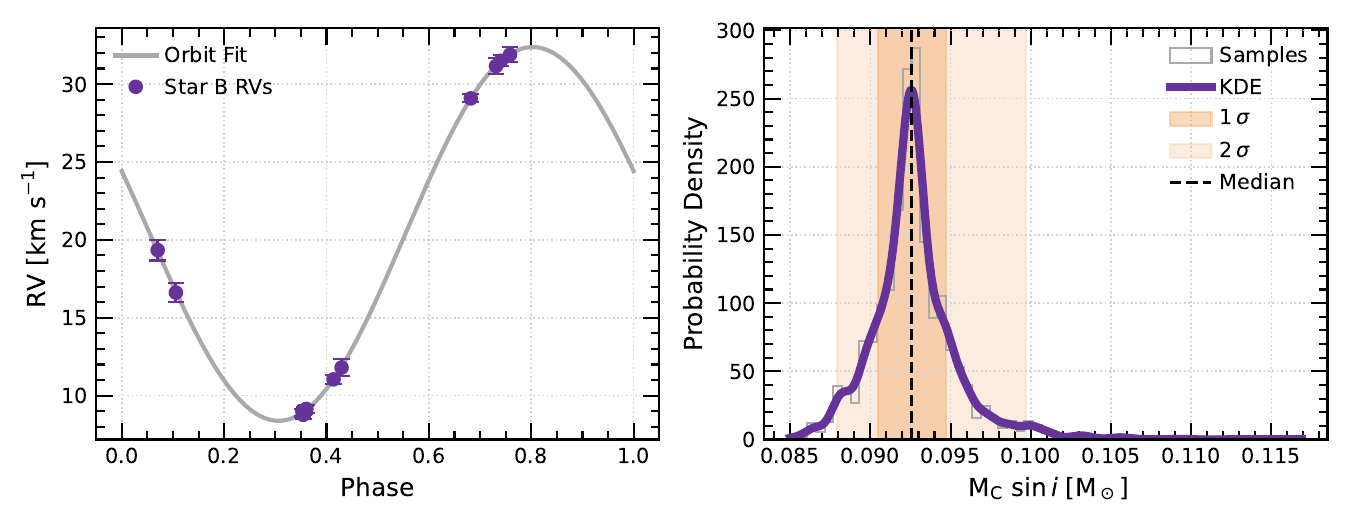}
    \includegraphics[width=0.3\linewidth]{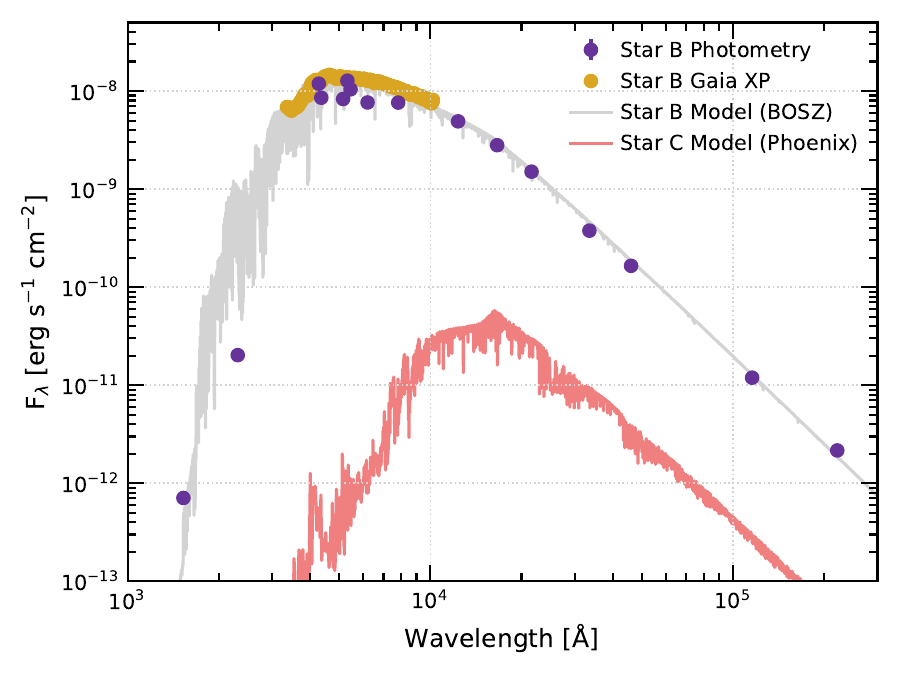}
    \caption{
    Left: A phase-folded RV curve using the near-circular, $P=3.026$~day orbit computed in Section~\ref{sec:orbit}.
    Center: Samples drawn from the \texttt{periapsis} posterior for $M_C \sin{i}$ (gray; Section~\ref{sec:orbit}), along with a KDE of the distribution (purple) and shaded bands showing the 1$\sigma$ and 2$\sigma$ intervals (peach). 
    Right: Literature photometry for Star~B (purple and gold; Section~\ref{sec:data_phot}), along with a BOSZ model for Star~B's spectroscopically-determined properties (gray; Section~\ref{sec:data_spectra}) and a Phoenix model for Star~C's inferred properties (pink; Section~\ref{sec:orbit}). 
    }
    \label{fig:results}
\end{figure*}

The results from these analyses are shown in Figure~\ref{fig:results} for the \texttt{periapsis} values, and all values are given in Table~\ref{tab:wb74c_results}. The left panel shows the phase-folded RV curve. In the center panel is shown the distribution of minimum secondary mass of $M_C \sin{i}$. For the \texttt{periapsis} analysis, assuming $M_B = 1.11$~M$_\odot$ (1.37~M$_\odot$) yields a minimum secondary mass of $M_C \sin{i}=0.093$~M$_\odot$ (0.106~M$_\odot$), an eccentricity of $e=0.004$ (0.007), and identical periods $P=3.026$~days; the $M_B = 1.11$~M$_\odot$ scenario is plotted. Analysis for \texttt{The Joker}, when assuming $M_B = 1.11$ $M_\odot$ ($1.37$ $M_\odot$), yields a minimum secondary mass of $M_C \sin{i}=0.091$~M$_\odot$ (0.106~M$_\odot$), identical eccentricities $e=0.02$, and identical periods $P=3.022$~days.

\begin{deluxetable*}{c|cc|cc|ch}
\tablecaption{\hdid\,BC Properties 
    \label{tab:wb74c_results}
    }
\tablewidth{0pt} 
\tablehead{
    \colhead{Quantity} & 
    \multicolumn{2}{c}{Value (\texttt{periapsis})} &
    \multicolumn{2}{c}{Value (\texttt{Joker})} & 
    \colhead{Notes} & 
    \nocolhead{Internal Notes}
}
\startdata
$M_B$ [M$_\odot$]/$R_B$ [R$_\odot$] & 1.11/1.3 & 1.37/1.59 & 1.11/1.3 & 1.37/1.59 &  Section~\ref{sec:data_spectra} & \\
\cline{2-6}
$\rm P_{orb}$ [d] & 3.025$^{+0.007}_{-0.009}$ & 3.025$^{+0.007}_{-0.008}$ & 3.024 $^{+0.007}_{-0.006}$ & 3.024$^{+0.007}_{-0.006}$ & \multirow{5}{*}{Section~\ref{sec:orbit}} & \\
Eccentricity & 0.006$^{+0.043}_{-0.006}$ & 0.005$^{+0.044}_{-0.005}$ & 0.024 $^{+0.016}_{-0.019}$ & 0.024$^{+0.016}_{-0.019}$&  & Will not print \\
$M_C \sin{i}$ [M$_\odot$] & 0.093$^{+0.002}_{-0.002}$ & 0.106$^{+0.002}_{-0.002}$ & 0.093$^{+0.003}_{-0.004}$ & 0.106$^{+0.004}_{-0.002}$ & & \\
$\gamma$ [km~s$^{-1}$] & 20.4$^{+0.1}_{-0.1}$ & 20.4$^{+0.1}_{-0.1}$ & 20.4$^{+0.2}_{-0.1}$ & 20.4$^{+0.2}_{-0.1}$ & & \\
$a\sin{i}$ [AU] & 0.016 & 0.016 & 0.021 & 0.018 & & \\
\hline
$\sin i$ & 0.46$^{+0.02}_{-0.02}$ & 0.38$^{+0.02}_{-0.02}$ & 0.46$^{+0.02}_{-0.01}$ & 0.38 $^{+0.02}_{-0.03}$ & \multirow{2}{*}{Section~\ref{sec:orbit}} &  \\
$M_C$ [M$_\odot$] & 0.20$^{+0.01}_{-0.01}$ & 0.28$^{+0.02}_{-0.02}$ & 0.21$^{+0.01}_{-0.01}$ & 0.30$^{+0.04}_{-0.01}$ & & \\
\enddata
\end{deluxetable*}

If the TESS-derived period from Section~\ref{sec:data_phot} represents the rotation period of Star~B, we can use this period, the measured $v \sin{i}$ of Star~B, and an inferred radius $R_B$ of Star~B to infer the orbital inclination via Equation~\ref{eq:sini}, 
assuming a spherical star with negligible differential rotation \citep[e.g.,][]{Fetherolf_2025_rotation}. Using $v_B \sin{i} = 7.481\pm 0.308$~km~s$^{-1}$, $R_B=1.3$~R$_\odot$ (1.59~R$_\odot$) (and associated $M_B$ from Section~\ref{sec:data_spectra}), and $P_{\rm rot}=4.07 \pm 0.002$~d, we find a $\sin{i}=0.46 \pm 0.02$ ($0.38 \pm 0.02$), corresponding to an inclination $i=27.3\left(^{+1.2}_{-1.1}\right)^\circ$ (22.1$\left(^{+0.9}_{-1.0}\right)^\circ$).

Under the assumption that Star~B's rotational variability dominates the TESS light curve, then, the hidden companion (Star~C) has a true mass of $M_C=0.2-0.28$~M$_\odot$, and the system has a true separation of $a_{\rm BC}=0.03-0.04$~AU ($7.5-9.1$~R$_\odot$), depending on the mass and radius adopted for Star~B (Table~\ref{tab:wb74c_results}).

Gaia~DR4 \citep{gaiadr4}, released after the completion of this analysis, provides additional RVs and time-series astrometry for Star~B \citep{Sahlmann_2026_dr4}. Fitting only to the Gaia RVs, or including them with our prior RVs, result in identical orbital values and Star~C properties. Including the astrometry in the \texttt{periapsis} fit provides an independent estimate for inclination that is slightly lower than the one presented here, leading to a Star~C mass that is 0.08--0.18~M$_\odot$ larger. A more complete analysis with all available data is reserved for future work.

Both approaches to obtaining $\sin{i}$, and thus both $M_C$ mass estimates, point to Star~C being an M~dwarf companion; a white dwarf of comparable mass would fall in the Extremely Low Mass regime \citep[ELM; e.g.,][]{Brown_2010_elm}, and the chemical homogeneity between Stars~A and B argue strongly against the kind of significant mass transfer needed to produce such white dwarfs \citep[e.g.][]{Marsh_1995_elm,Sun_2018_elmformation}.
To find a representative SED for illustrative purposes, we used the M~dwarf catalog of \citet{Mann_2015_mdwarfs} to identify 23 stars with $M=0.26 \pm 0.1$~M$_\odot$ and $\rm [Fe/H] > 0$~dex, which have a median $T_{\rm eff} = 3227$~K and median $\log{g}=4.9$. The closest PHOENIX model\footnote{Downloaded from \url{https://www.stsci.edu/hst/instrumentation/reference-data-for-calibration-and-tools/astronomical-catalogs/phoenix-models-available-in-synphot}} ($T_{\rm eff}=3200$~K, $\log{g}=5$, $\rm [M/H]=+0.3$; \citealp{Allard_2003_phoenix,Allard_2012_phoenix}) is shown in the right-hand panel of Figure~\ref{fig:results}, along with Star~B's literature (spectro)photometry (Section~\ref{sec:data_phot}).

\section{Discussion and Summary}
\label{sec:discussion}

Among the most remarkable aspects of the system's architecture are the extreme mass ratio ($\frac{M_C}{M_B} = 0.2$) and small separation ($\sim$0.04~AU) between Stars~B and C. There do not appear to be any ongoing direct interactions via mass transfer; using the \citet{Eggleton_1983_rochelobe} approximation for $R_L$:
\begin{equation}
    \frac{R_L}{a} = \frac{0.49 q^{2/3}}{0.6 q^{2/3} + \ln{\left(1+q^{1/3}\right)}},
\end{equation}
Star~B is only filling $\sim$30\% of its Roche lobe, and Star~C is filling $\sim$12\% of its Roche lobe, assuming the median radius of 0.29--0.32~R$_\odot$ from the \citet{Mann_2015_mdwarfs} catalog (Section~\ref{sec:orbit}). However, at a present-day separation, tidal interactions between the two stars have likely influenced the system's dynamical evolution.  As discussed in detail in \citet{Sethi2026}, tidal interactions push the system toward three states: 1) orbital circularization (a reduction in eccentricity), 2) synchronization (where $P_{\rm rot} = P_{\rm orb}$), and 3) spin-orbit alignment (where the rotation axes of both stars align with the orbital plane).  Indeed, the system has a low orbital eccentricity ($e \le 0.02$) supportive of tidal circularization.  At $\rm P_{orb} = 3.02$ days, the BC system is approaching the tidal synchronization zone identified by \citet{Sethi2026} as the orbital period regime where the majority of FGK-M binaries are tidally locked. Our TESS light curve analysis, however, suggests a 4:3 ratio of $\rm P_{rot}$ to $\rm P_{orb}$ which may indicate that the system has not fully synchronized, though again, a resolved light curve of Star~B would be required to confirm this (and the Gaia~DR4 light curve is too sparsely sampled).

Beyond affecting the dynamics, the close proximity of Star C to B could also lead to interactions that affect the stellar surface.  Unlike Star A, Star~B exhibits Ca~H~\&~K emission suggestive of enhanced magnetic activity, something that can be induced by tidal interactions with the close companion \citep[e.g.,][]{Ding2024}. Though this is circumstantial evidence, because the activity differences could be simply due to offset magnetic duty cycles for the two stars, tidal interactions could also explain Star B's anomalous lithium abundance. 

As discussed in Section~\ref{sec:intro}, between $\sim$6200~K and $\sim$6800~K (the lithium dip), single stars undergo particularly efficient lithium depletion (see review of \citet{Charbonnel2026} and references therein).  While the exact mechanisms that drive this depletion are still under debate and the subject of active modeling efforts \citep[e.g.,][]{Talon1998, Aerts2019, Dumont2021, Jouve2026, Caballero2026}, evidence suggests that differential internal rotation, which induces turbulent shear and meridional circulation that draws surface lithium into the destructive, hot inner layers, plays an important role.  This differential rotation is caused by angular momentum loss through magnetic winds at the stellar surface, which leads to non-uniform rotation that spins down the outer stellar layers.  

In the case of tidal interactions with a close companion, however, differential rotation is suppressed because angular momentum loss is counteracted by tides that replenish it from the companion's orbit.  The star is therefore forced to rotate as a solid body, much like stars hotter than the lithium dip \citep[e.g.,][]{Sun2025_Lithium}.  Without differential rotation-driven mixing, surface lithium is undisturbed.  Tidal suppression of lithium depletion has been used to explain the lithium-richness observed in X-ray binaries \citep[e.g.,][]{Maccarone2005, Casares2007}.  Even though we do not suspect mass transfer or direct contact in this case, we do note that, intriguingly, there is an extended X-ray-bright source seen in eROSITA at this location\footnote{\url{https://erosita.mpe.mpg.de/erodat/catalogue/source_view/DR2_Main/sm03_138066_020_ML00008_001_c030}}.

The compilation of literature photometry and some additional figures non-essential to the analysis and findings of this paper, but of potential interest to readers, can be found at \textcolor{red}{\url{https://aleksandrawinkler.github.io/HD-79872/}}.

This triple stellar system offers unusually direct evidence that binarity can preserve surface lithium. Tidal interactions with the close companion (Star~C) may have suppressed the mixing that would otherwise deplete lithium in its primary (Star~B), whereas the wide companion (Star~A) retains the system’s ``default'' evolution. This natural laboratory isolates binary-driven lithium preservation from explanations requiring unusual birth composition or external pollution. Hierarchical wide binaries/triples like this can flip the normally confounding influence of multiplicity into a diagnostic tool for understanding the origin and diversity of lithium evolution.  Gaia DR4 will only expand the number of such triple systems where the impact of close binarity can be studied in a controlled way.

\begin{acknowledgments}
The authors are grateful to Matthew~Whitaker for help with the Gaia DR4 data and \texttt{periapsis} package, to Amaya~Sinha for helpful discussions about \texttt{The Joker}, to Madeleine~McKenzie and Rachel~McClure for insights into lithium depletion mechanisms, to Paul Mason for insights into tidal interactions in binary systems, and to Evan~Kirby and Tom~Wagg for constructive discussions.
CM is supported by the NSF Astronomy and Astrophysics Fellowship award number AST-2401638. EM and AW were also supported by CM's NSF award (AST-2401638).

Funding for the TESS mission is provided by NASA’s Science Mission directorate.

We acknowledge that the land on which most of the authors live and work, which is named for the Ute Tribe, is the traditional and ancestral homeland of the Shoshone, Paiute, Goshute, and Ute Tribes. The University of Utah recognizes and respects the enduring relationship that exists between many Indigenous peoples and their traditional homelands. We respect the sovereign relationship between tribes, states, and the federal government, and we affirm the University of Utah’s commitment to a partnership with Native Nations and Urban Indian communities through research, education, and community outreach activities.
\end{acknowledgments}

\begin{contribution}

AW collected the spectroscopic data, worked on the analysis, and wrote the paper. 
CM collected the spectroscopic data, worked on the analysis, wrote the paper, and provided scientific support and mentorship. 
GZ worked on the analysis, wrote the paper, and provided scientific support and mentorship. EK worked on the analysis of the Gaia DR4 data.
EM collected the spectroscopic data.
TW worked on the photometric analysis.

\end{contribution}

\facilities{Smith(TS2), Gemini:Gillett(MAROON-X)}

\software{
\texttt{astropy} \citep{astropy_2013,astropy_2018,astropy_2022,astropy_24340642}, \texttt{matplotlib} \citep{Hunter_2007_mpl}, \texttt{numpy} \citep{numpy_2020}, \texttt{pandas} \citep{McKinney_2010_pandas,pandas_2026}, \texttt{python} \citep{python_2009}, \texttt{scipy} \citep{scipy_2020,scipy_2026}, \texttt{astroquery} \citep{Ginsburg_2019_astroquery,astroquery_2025}, \texttt{Bokeh} \citep{Bokeh_2018}, \texttt{elk} \citep{Wainer_2023_elk,Wainer_2023_TESScatalog,elk_2023}, \texttt{Lightkurve} \citep{lightkurve_2018,Lightkurve_2021}, \texttt{scikit-learn} \citep{Pedregosa_2011_scikitlearn,Buitinck_2013_sklearnapi,scikit-learn_2026}, \texttt{tqdm} \citep{daCostaLuis_2026_tqdm}, \texttt{The Joker} \citep{PriceWhelan_2017_joker}, \texttt{periapsis} \citep{periapsis}.
Software citation information aggregated using \texttt{\href{https://flatironinstitute.github.io/software-citation-station/}{The Software Citation Station}} \citep{Wagg_2024_softwarecitation,software-citation_2025}.
}

\bibliography{main}{}

@ARTICLE{Karakas2014,
       author = {{Karakas}, Amanda I. and {Lattanzio}, John C.},
        title = "{The Dawes Review 2: Nucleosynthesis and Stellar Yields of Low- and Intermediate-Mass Single Stars}",
      journal = {\pasa},
         year = 2014,
        month = jul,
       volume = {31},
          eid = {e030},
        pages = {e030},
          doi = {10.1017/pasa.2014.21},
archivePrefix = {arXiv},
       eprint = {1405.0062},
 primaryClass = {astro-ph.SR},
       adsurl = {https://scixplorer.org/abs/2014PASA...31...30K}
}

@ARTICLE{McQuillan2013,
       author = {{McQuillan}, A. and {Mazeh}, T. and {Aigrain}, S.},
        title = "{Stellar Rotation Periods of the Kepler Objects of Interest: A Dearth of Close-in Planets around Fast Rotators}",
      journal = {\apjl},
         year = 2013,
        month = sep,
       volume = {775},
       number = {1},
          eid = {L11},
        pages = {L11},
          doi = {10.1088/2041-8205/775/1/L11},
archivePrefix = {arXiv},
       eprint = {1308.1845},
 primaryClass = {astro-ph.EP},
       adsurl = {https://scixplorer.org/abs/2013ApJ...775L..11M}
}

@ARTICLE{Soares-Furtado,
       author = {{Soares-Furtado}, Melinda and {Cantiello}, Matteo and {MacLeod}, Morgan and {Ness}, Melissa K.},
        title = "{Lithium Enrichment Signatures of Planetary Engulfment Events in Evolved Stars}",
      journal = {\aj},
         year = 2021,
        month = dec,
       volume = {162},
       number = {6},
          eid = {273},
        pages = {273},
          doi = {10.3847/1538-3881/ac273c},
archivePrefix = {arXiv},
       eprint = {2002.05275},
 primaryClass = {astro-ph.SR},
       adsurl = {https://scixplorer.org/abs/2021AJ....162..273S}
}

@INCOLLECTION{Hog2000,
       author = {{H{\o}g}, E.},
        title = "{Tycho Star Catalogs: The 2.5 Million Brightest Stars}",
    booktitle = {Encyclopedia of Astronomy and Astrophysics},
         year = 2000,
       editor = {{Murdin}, P.},
          eid = {2862},
        pages = {2862},
          doi = {10.1888/0333750888/2862},
       adsurl = {https://scixplorer.org/abs/2000eaa..bookE2862H}
}

@PROCEEDINGS{ESA1997,
        title = "{The HIPPARCOS and TYCHO catalogues. Astrometric and photometric star catalogues derived from the ESA HIPPARCOS Space Astrometry Mission}",
    booktitle = {ESA Special Publication},
         year = 1997,
       editor = {{ESA}},
       series = {ESA Special Publication},
       volume = {1200},
        month = jan,
       adsurl = {https://scixplorer.org/abs/1997ESASP1200.....E}
}

@ARTICLE{Heiter2021,
       author = {{Heiter}, U. and {Lind}, K. and {Bergemann}, M. and {Asplund}, M. and {Mikolaitis}, {\v{S}}. and {Barklem}, P.~S. and {Masseron}, T. and {de Laverny}, P. and {Magrini}, L. and {Edvardsson}, B. and et al.},
        title = "{Atomic data for the Gaia-ESO Survey}",
      journal = {\aap},
         year = 2021,
        month = jan,
       volume = {645},
          eid = {A106},
        pages = {A106},
          doi = {10.1051/0004-6361/201936291},
archivePrefix = {arXiv},
       eprint = {2011.02049},
 primaryClass = {astro-ph.IM},
       adsurl = {https://scixplorer.org/abs/2021A&A...645A.106H}
}

@ARTICLE{Kraft1965,
       author = {{Kraft}, Robert P.},
        title = "{Studies of Steller Rotation. I. Comparison of Rotational Velocities in the Hyades and Coma Clusters.}",
      journal = {\apj},
         year = 1965,
        month = aug,
       volume = {142},
        pages = {681},
          doi = {10.1086/148330},
       adsurl = {https://scixplorer.org/abs/1965ApJ...142..681K}
}

@ARTICLE{Zhang2023,
       author = {{Zhang}, Zhoujian and {Molli{\`e}re}, Paul and {Hawkins}, Keith and {Manea}, Catherine and {Fortney}, Jonathan J. and {Morley}, Caroline V. and {Skemer}, Andrew and {Marley}, Mark S. and {Bowler}, Brendan P. and {Carter}, Aarynn L. and et al.},
        title = "{ELemental abundances of Planets and brown dwarfs Imaged around Stars (ELPIS). I. Potential Metal Enrichment of the Exoplanet AF Lep b and a Novel Retrieval Approach for Cloudy Self-luminous Atmospheres}",
      journal = {\aj},
         year = 2023,
        month = nov,
       volume = {166},
       number = {5},
          eid = {198},
        pages = {198},
          doi = {10.3847/1538-3881/acf768},
archivePrefix = {arXiv},
       eprint = {2309.02488},
 primaryClass = {astro-ph.EP},
       adsurl = {https://scixplorer.org/abs/2023AJ....166..198Z}
}

@ARTICLE{Phillips2026,
       author = {{Phillips}, Caprice L. and {Bedell}, Megan and {Manea}, Catherine and {Duck}, Alison and {Asnodkar}, Anusha Pai and {Griffith}, Emily J. and {Rothermich}, Austin and {Calamari}, Emily and {Faherty}, Jacqueline K. and {Burningham}, Ben and et al.},
        title = "{Benchmark Brown Dwarf Systems. I. Chemical Abundance Analysis of FGK Stars with Wide-separation Brown Dwarf Companions Using PEPSI}",
      journal = {\apj},
         year = 2026,
        month = sep,
       volume = {1008},
       number = {1},
          eid = {67},
        pages = {67},
          doi = {10.3847/1538-4357/ae88e9},
archivePrefix = {arXiv},
       eprint = {2607.09851},
 primaryClass = {astro-ph.SR},
       adsurl = {https://scixplorer.org/abs/2026ApJ..1008...67P}
}

@ARTICLE{Rothermich2026,
       author = {{Rothermich}, Austin and {Faherty}, Jacqueline K. and {Burningham}, Ben and {Manea}, Catherine and {Calamari}, Emily and {Su{\'a}rez}, Genaro and {Bardalez Gagliuffi}, Daniella C. and {Brewer}, John M. and {Cruz}, Kelle L. and {Gaarn}, Josefine and et al.},
        title = "{Sinking Silicates. I. Characterizing the Benchmark System Containing the T0 Brown Dwarf CWISEJ210640.16+250729.0 using JWST}",
      journal = {\apj},
         year = 2026,
        month = nov,
       volume = {1011},
       number = {1},
          eid = {133},
        pages = {133},
          doi = {10.3847/1538-4357/aea4b2},
archivePrefix = {arXiv},
       eprint = {2609.13433},
 primaryClass = {astro-ph.SR},
       adsurl = {https://scixplorer.org/abs/2026ApJ..1011..133R}
}

@ARTICLE{Behmard2025,
       author = {{Behmard}, Aida and {Ness}, Melissa K. and {Casey}, Andrew R. and {Angus}, Ruth and {Cunha}, Katia and {Souto}, Diogo and {Lu}, Yuxi(Lucy) and {Johnson}, Jennifer A.},
        title = "{A Data-driven M Dwarf Model and Detailed Abundances for {\ensuremath{\sim}}17,000 M Dwarfs in SDSS-V}",
      journal = {\apj},
         year = 2025,
        month = mar,
       volume = {982},
       number = {1},
          eid = {13},
        pages = {13},
          doi = {10.3847/1538-4357/adaf1f},
archivePrefix = {arXiv},
       eprint = {2501.14955},
 primaryClass = {astro-ph.SR},
       adsurl = {https://scixplorer.org/abs/2025ApJ...982...13B}
}

@BOOK{Galilei1613,
  author    = {{Galilei}, G.},
  title     = {Istoria e dimostrazioni intorno alle macchie solari e loro accidenti},
  publisher = {Giacomo Mascardi},
  address   = {Rome},
  year      = 1613
}

@ARTICLE{Duncan1991,
       author = {{Duncan}, Douglas K. and {Vaughan}, Arthur H. and {Wilson}, Olin C. and {Preston}, George W. and {Frazer}, James and {Lanning}, Howard and {Misch}, Anthony and {Mueller}, Jean and {Soyumer}, David and {Woodard}, L. and et al.},
        title = "{CA II H and K Measurements Made at Mount Wilson Observatory, 1966--1983}",
      journal = {\apjs},
         year = 1991,
        month = may,
       volume = {76},
        pages = {383},
          doi = {10.1086/191572},
       adsurl = {https://scixplorer.org/abs/1991ApJS...76..383D}
}

@ARTICLE{Henry1996,
       author = {{Henry}, Todd J. and {Soderblom}, David R. and {Donahue}, Robert A. and {Baliunas}, Sallie L.},
        title = "{A Survey of Ca II H and K Chromospheric Emission in Southern Solar-Type Stars}",
      journal = {\aj},
         year = 1996,
        month = jan,
       volume = {111},
        pages = {439},
          doi = {10.1086/117796},
       adsurl = {https://scixplorer.org/abs/1996AJ....111..439H}
}

@ARTICLE{Noyes1984,
       author = {{Noyes}, R.~W. and {Hartmann}, L.~W. and {Baliunas}, S.~L. and {Duncan}, D.~K. and {Vaughan}, A.~H.},
        title = "{Rotation, convection, and magnetic activity in lower main-sequence stars.}",
      journal = {\apj},
         year = 1984,
        month = apr,
       volume = {279},
        pages = {763-777},
          doi = {10.1086/161945},
       adsurl = {https://scixplorer.org/abs/1984ApJ...279..763N}
}

@ARTICLE{Casares2007,
       author = {{Casares}, J. and {Bonifacio}, P. and {Gonz{\'a}lez Hern{\'a}ndez}, J.~I. and {Molaro}, P. and {Zoccali}, M.},
        title = "{The isotopic \^6Li/\^7Li ratio in Centaurus X-4 and the origin of Li in X-ray binaries}",
      journal = {\aap},
         year = 2007,
        month = aug,
       volume = {470},
       number = {3},
        pages = {1033-1041},
          doi = {10.1051/0004-6361:20066875},
archivePrefix = {arXiv},
       eprint = {0705.3350},
 primaryClass = {astro-ph},
       adsurl = {https://scixplorer.org/abs/2007A&A...470.1033C}
}

@ARTICLE{Maccarone2005,
       author = {{Maccarone}, T.~J. and {Jonker}, P.~G. and {Sills}, A.~I.},
        title = "{Lithium enhancement in X-ray binaries due to stellar rotation}",
      journal = {\aap},
         year = 2005,
        month = jun,
       volume = {436},
       number = {2},
        pages = {671-675},
          doi = {10.1051/0004-6361:20052791},
archivePrefix = {arXiv},
       eprint = {astro-ph/0503211},
 primaryClass = {astro-ph},
       adsurl = {https://scixplorer.org/abs/2005A&A...436..671M}
}

@ARTICLE{Talon1998,
       author = {{Talon}, Suzanne and {Charbonnel}, Corinne},
        title = "{The Li dip: a probe of angular momentum transport in low mass stars}",
      journal = {\aap},
         year = 1998,
        month = jul,
       volume = {335},
        pages = {959-968},
          doi = {10.48550/arXiv.astro-ph/9804211},
archivePrefix = {arXiv},
       eprint = {astro-ph/9804211},
 primaryClass = {astro-ph},
       adsurl = {https://scixplorer.org/abs/1998A&A...335..959T}
}

@ARTICLE{Aerts2019,
       author = {{Aerts}, Conny and {Mathis}, St{\'e}phane and {Rogers}, Tamara M.},
        title = "{Angular Momentum Transport in Stellar Interiors}",
      journal = {\araa},
         year = 2019,
        month = aug,
       volume = {57},
        pages = {35-78},
          doi = {10.1146/annurev-astro-091918-104359},
archivePrefix = {arXiv},
       eprint = {1809.07779},
 primaryClass = {astro-ph.SR},
       adsurl = {https://scixplorer.org/abs/2019ARA&A..57...35A}
}

@ARTICLE{Caballero2026,
       author = {{Caballero Navarro}, R. and {Garc{\'\i}a Hern{\'a}ndez}, A. and {Su{\'a}rez}, J.~C.},
        title = "{Variable magnetic field and adaptive mixing-length: reproducing Li abundances and constraining rotational evolution of solar-type stars in clusters}",
      journal = {\mnras},
         year = 2026,
        month = may,
       volume = {548},
       number = {1},
          eid = {stag524},
        pages = {stag524},
          doi = {10.1093/mnras/stag524},
archivePrefix = {arXiv},
       eprint = {2603.08985},
 primaryClass = {astro-ph.SR},
       adsurl = {https://scixplorer.org/abs/2026MNRAS.548ag524C}
}

@ARTICLE{Jouve2026,
       author = {{Jouve}, L. and {Ligni{\`e}res}, F. and {Guilet}, J. and {Vanbesien}, A.},
        title = "{Transport of angular momentum and chemical elements by the magneto-rotational instability dynamo in stellar radiative zones}",
      journal = {\aap},
         year = 2026,
        month = oct,
       volume = {714},
          eid = {A101},
        pages = {A101},
          doi = {10.1051/0004-6361/202660605},
archivePrefix = {arXiv},
       eprint = {2607.21059},
 primaryClass = {astro-ph.SR},
       adsurl = {https://scixplorer.org/abs/2026A&A...714A.101J}
}

@ARTICLE{Charbonnel2026,
       author = {{Charbonnel}, Corinne and {Prantzos}, Nikos},
        title = "{Lithium as a Probe of Stellar and Galactic Physics}",
      journal = {\araa},
         year = 2026,
        month = aug,
       volume = {64},
       number = {1},
        pages = {587-627},
          doi = {10.1146/annurev-astro-051024-023342},
archivePrefix = {arXiv},
       eprint = {2602.17470},
 primaryClass = {astro-ph.SR},
       adsurl = {https://scixplorer.org/abs/2026ARA&A..64..587C}
}

@ARTICLE{Boesgaard2016,
       author = {{Boesgaard}, Ann Merchant and {Lum}, Michael G. and {Deliyannis}, Constantine P. and {King}, Jeremy R. and {Pinsonneault}, Marc H. and {Somers}, Garrett},
        title = "{Boron Abundances Across the {\textquotedblleft}Li-Be Dip{\textquotedblright} in the Hyades Cluster}",
      journal = {\apj},
         year = 2016,
        month = oct,
       volume = {830},
       number = {1},
          eid = {49},
        pages = {49},
          doi = {10.3847/0004-637X/830/1/49},
archivePrefix = {arXiv},
       eprint = {1606.07117},
 primaryClass = {astro-ph.SR},
       adsurl = {https://scixplorer.org/abs/2016ApJ...830...49B}
}

@ARTICLE{Steinhauer2004,
       author = {{Steinhauer}, Aaron and {Deliyannis}, Constantine P.},
        title = "{WIYN/Hydra Detection of Lithium Depletion in F Stars of the Young Open Cluster M35 and Implications for the Development of the Lithium Gap}",
      journal = {\apjl},
         year = 2004,
        month = oct,
       volume = {614},
       number = {1},
        pages = {L65-L68},
          doi = {10.1086/424689},
archivePrefix = {arXiv},
       eprint = {astro-ph/0408052},
 primaryClass = {astro-ph},
       adsurl = {https://scixplorer.org/abs/2004ApJ...614L..65S}
}

@ARTICLE{Pasquini2001,
       author = {{Pasquini}, L. and {Randich}, S. and {Pallavicini}, R.},
        title = "{Lithium in the intermediate age cluster <ASTROBJ>NGC 3680</ASTROBJ>: Following Li evolution along the C-M diagram}",
      journal = {\aap},
         year = 2001,
        month = aug,
       volume = {374},
        pages = {1017-1029},
          doi = {10.1051/0004-6361:20010822},
       adsurl = {https://scixplorer.org/abs/2001A&A...374.1017P}
}

@ARTICLE{Burkhart2000,
       author = {{Burkhart}, C. and {Coupry}, M.~F.},
        title = "{The Pleiades, Coma, Hyades, and Praesepe open clusters: Li, Al, Si, S, Fe, Ni, and Eu abundances compared in A stars}",
      journal = {\aap},
         year = 2000,
        month = feb,
       volume = {354},
        pages = {216-228},
       adsurl = {https://scixplorer.org/abs/2000A&A...354..216B}
}

@ARTICLE{Balachandran1995,
       author = {{Balachandran}, Suchitra},
        title = "{The Lithium Dip in M67: Comparison with the Hyades, Praesepe, and NGC 752 Clusters}",
      journal = {\apj},
         year = 1995,
        month = jun,
       volume = {446},
        pages = {203},
          doi = {10.1086/175779},
       adsurl = {https://scixplorer.org/abs/1995ApJ...446..203B}
}

@ARTICLE{Soderblom1993b,
       author = {{Soderblom}, David R. and {Jones}, Burton F. and {Balachandran}, Suchitra and {Stauffer}, John R. and {Duncan}, Douglas K. and {Fedele}, Stephen B. and {Hudon}, J.~D.},
        title = "{The Evolution of the Lithium Abundances of Solar-Type Stars. III. The Pleiades}",
      journal = {\aj},
         year = 1993,
        month = sep,
       volume = {106},
        pages = {1059},
          doi = {10.1086/116704},
       adsurl = {https://scixplorer.org/abs/1993AJ....106.1059S}
}

@ARTICLE{Hobbs1986,
       author = {{Hobbs}, L.~M. and {Pilachowski}, Catherine},
        title = "{Lithium in M67}",
      journal = {\apjl},
         year = 1986,
        month = dec,
       volume = {311},
        pages = {L37},
          doi = {10.1086/184794},
       adsurl = {https://scixplorer.org/abs/1986ApJ...311L..37H}
}

@ARTICLE{Hobbs1988,
       author = {{Hobbs}, L.~M. and {Pilachowski}, Catherine},
        title = "{Lithium in Old Open Clusters: NGC 188}",
      journal = {\apj},
         year = 1988,
        month = nov,
       volume = {334},
        pages = {734},
          doi = {10.1086/166874},
       adsurl = {https://scixplorer.org/abs/1988ApJ...334..734H}
}

@ARTICLE{Wallerstein1965,
       author = {{Wallerstein}, George and {Herbig}, G.~H. and {Conti}, Peter S.},
        title = "{Observations of the Lithium Content of Main-Sequence Stars in the Hyades.}",
      journal = {\apj},
         year = 1965,
        month = feb,
       volume = {141},
        pages = {610},
          doi = {10.1086/148148},
       adsurl = {https://scixplorer.org/abs/1965ApJ...141..610W}
}

@ARTICLE{Sahlmann_2026_dr4,
       author = {{Sahlmann}, J. and {Delisle}, J.-B. and {Holl}, B.},
        title = "{Gaia Data Release 4: [title from ADS]}",
      journal = {\aap},
         year = 2026,
         note = {in press}
}

@ARTICLE{Ding2024,
       author = {{Ding}, Yuedan and {Zhang}, Shidi and {Han}, Henggeng and {Cui}, Wenyuan and {Wang}, Song and {Fang}, Min and {Gao}, Yawei},
        title = "{Double-edged Sword: The Influence of Tidal Interaction on Stellar Activity in Binaries}",
      journal = {\apj},
         year = 2024,
        month = dec,
       volume = {976},
       number = {2},
          eid = {243},
        pages = {243},
          doi = {10.3847/1538-4357/ad8eb9},
archivePrefix = {arXiv},
       eprint = {2410.15039},
 primaryClass = {astro-ph.SR},
       adsurl = {https://scixplorer.org/abs/2024ApJ...976..243D}
}

@ARTICLE{Sun2025_Lithium,
       author = {{Sun}, Qinghui and {Ting}, Yuan-Sen and {Liu}, Fan and {Wang}, Sharon Xuesong and {Anthony-Twarog}, Barbara J. and {Twarog}, Bruce A. and {Yang}, Jia-Yi and {Chen}, Di-Chang and {Karakas}, Amanda I. and {Xie}, Ji-Wei and et al.},
        title = "{C3PO. III. On the Lithium Signatures following Planet Engulfment by Stars}",
      journal = {\apj},
         year = 2025,
        month = jan,
       volume = {978},
       number = {1},
          eid = {107},
        pages = {107},
          doi = {10.3847/1538-4357/ad8dc3},
archivePrefix = {arXiv},
       eprint = {2410.20632},
 primaryClass = {astro-ph.EP},
       adsurl = {https://scixplorer.org/abs/2025ApJ...978..107S}
}

@ARTICLE{Dumont2021,
       author = {{Dumont}, T. and {Charbonnel}, C. and {Palacios}, A. and {Borisov}, S.},
        title = "{Lithium depletion and angular momentum transport in F-type and G-type stars in Galactic open clusters}",
      journal = {\aap},
         year = 2021,
        month = oct,
       volume = {654},
          eid = {A46},
        pages = {A46},
          doi = {10.1051/0004-6361/202141094},
archivePrefix = {arXiv},
       eprint = {2107.12060},
 primaryClass = {astro-ph.SR},
       adsurl = {https://scixplorer.org/abs/2021A&A...654A..46D}
}

@ARTICLE{Charbonnel1992,
       author = {{Charbonnel}, C. and {Vauclair}, S. and {Zahn}, J.-P.},
        title = "{Rotation-induced mixing and lithium depletion in galactic clusters.}",
      journal = {\aap},
         year = 1992,
        month = feb,
       volume = {255},
        pages = {191-199},
       adsurl = {https://scixplorer.org/abs/1992A&A...255..191C}
}

@ARTICLE{periapsis,
       author = {{Kerr}, Evan and {Whitaker}, Matthew and {Seth}, Anil and {Strader}, Jay and {H{\"a}berle}, Maximilian and {Kamann}, Sebastian},
        title = "{periapsis: A Comprehensive Orbital Fitting Package}",
      journal = {arXiv e-prints},
         year = 2026,
        month = nov,
          eid = {arXiv:2611.34753},
        pages = {arXiv:2611.34753},
          doi = {10.48550/arXiv.2611.34753},
archivePrefix = {arXiv},
       eprint = {2611.34753},
 primaryClass = {astro-ph.SR},
       adsurl = {https://scixplorer.org/abs/2026arXiv261134753K}
}

@ARTICLE{Martin2018,
       author = {{Mart{\'\i}n}, Eduardo L. and {Lodieu}, Nicolas and {Pavlenko}, Yakiv and {B{\'e}jar}, V{\'\i}ctor J.~S.},
        title = "{The Lithium Depletion Boundary and the Age of the Hyades Cluster}",
      journal = {\apj},
         year = 2018,
        month = mar,
       volume = {856},
       number = {1},
          eid = {40},
        pages = {40},
          doi = {10.3847/1538-4357/aaaeb8},
archivePrefix = {arXiv},
       eprint = {1802.07155},
 primaryClass = {astro-ph.SR},
       adsurl = {https://scixplorer.org/abs/2018ApJ...856...40M}
}

@ARTICLE{Sethi2026,
       author = {{Sethi}, Ritika and {Martin}, David V. and {Barker}, Adrian J. and {Maxted}, Pierre F.~L. and {Triaud}, Amaury H.~M.~J. and {Kunovac}, Vedad and {Tubthong}, Wata and {Duck}, Alison and {Bouchy}, Fran{\c{c}}ois and {Udry}, St{\'e}phane},
        title = "{EBLM XVII ─ tidal synchronization and circularization in tight stellar binaries}",
      journal = {\mnras},
         year = 2026,
        month = apr,
       volume = {547},
       number = {4},
          eid = {stag454},
        pages = {stag454},
          doi = {10.1093/mnras/stag454},
       adsurl = {https://scixplorer.org/abs/2026MNRAS.547ag454S}
}

@article{Anders_2022_sh,
	author = {{Anders}, F. and {Khalatyan}, A. and {Queiroz}, A.~B.~A. and {Chiappini}, C. and {Ard{\`e}vol}, J. and {Casamiquela}, L. and {Figueras}, F. and {Jim{\'e}nez-Arranz}, {\'O}. and {Jordi}, C. and {Mongui{\'o}}, M. and {Romero-G{\'o}mez}, M. and {Altamirano}, D. and {Antoja}, T. and {Assaad}, R. and {Cantat-Gaudin}, T. and {Castro-Ginard}, A. and {Enke}, H. and {Girardi}, L. and {Guiglion}, G. and {Khan}, S. and {Luri}, X. and {Miglio}, A. and {Minchev}, I. and {Ramos}, P. and {Santiago}, B.~X. and {Steinmetz}, M.},
	journal = {\aap},
	month = feb,
	pages = {A91},
	title = {{Photo-astrometric distances, extinctions, and astrophysical parameters for Gaia EDR3 stars brighter than G = 18.5}},
	volume = {658},
	year = 2022}

@article{Stassun_2019_tic,
	author = {{Stassun}, Keivan G. and {Oelkers}, Ryan J. and {Paegert}, Martin and {Torres}, Guillermo and {Pepper}, Joshua and {De Lee}, Nathan and {Collins}, Kevin and {Latham}, David W. and {Muirhead}, Philip S. and {Chittidi}, Jay and et al.},
	journal = {\aj},
	month = oct,
	number = {4},
	pages = {138},
	title = {{The Revised TESS Input Catalog and Candidate Target List}},
	volume = {158},
	year = 2019}

@INPROCEEDINGS{MAROON-X,
       author = {{Seifahrt}, Andreas and {St{\"u}rmer}, Julian and {Bean}, Jacob L. and {Schwab}, Christian},
        title = "{MAROON-X: a radial velocity spectrograph for the Gemini Observatory}",
    booktitle = {Ground-based and Airborne Instrumentation for Astronomy VII},
         year = 2018,
       editor = {{Evans}, Christopher J. and {Simard}, Luc and {Takami}, Hideki},
       series = {Society of Photo-Optical Instrumentation Engineers (SPIE) Conference Series},
       volume = {10702},
        month = jul,
          eid = {107026D},
        pages = {107026D},
          doi = {10.1117/12.2312936},
archivePrefix = {arXiv},
       eprint = {1805.09276},
 primaryClass = {astro-ph.IM},
       adsurl = {https://ui.adsabs.harvard.edu/abs/2018SPIE10702E..6DS}
}

@ARTICLE{Wang2024,
       author = {{Wang}, Ella Xi and {Nordlander}, Thomas and {Buder}, Sven and {Ciuc{\u{a}}}, Ioana and {Soen}, Alexander and {Martell}, Sarah and {Ness}, Melissa and {Lind}, Karin and {McKenzie}, Madeleine and {Stello}, Dennis},
        title = "{3D NLTE Lithium abundances for late-type stars in GALAH DR3}",
      journal = {\mnras},
         year = 2024,
        month = mar,
       volume = {528},
       number = {3},
        pages = {5394-5411},
          doi = {10.1093/mnras/stae385},
archivePrefix = {arXiv},
       eprint = {2402.02669},
 primaryClass = {astro-ph.SR},
       adsurl = {https://scixplorer.org/abs/2024MNRAS.528.5394W}
}

@ARTICLE{Serna2021,
       author = {{Serna}, Javier and {Hernandez}, Jesus and {Kounkel}, Marina and {Manzo-Mart{\'\i}nez}, Ezequiel and {Roman-Lopes}, Alexandre and {Rom{\'a}n-Z{\'u}{\~n}iga}, Carlos G. and {Gracia Batista}, Maria and {Pinz{\'o}n}, Giovanni and {Calvet}, Nuria and {Brice{\~n}o}, Cesar and {Tapia}, Mauricio and {Su{\'a}rez}, Genaro and {Pe{\~n}a Ram{\'\i}rez}, Karla and {Stassun}, Keivan G. and {Covey}, Kevin and {Vargas-Gonz{\'a}lez}, J. and {Fern{\'a}ndez-Trincado}, Jos{\'e} G.},
        title = "{Stellar Rotation of T Tauri Stars in the Orion Star-forming Complex}",
      journal = {\apj},
         year = 2021,
        month = dec,
       volume = {923},
       number = {2},
          eid = {177},
        pages = {177},
          doi = {10.3847/1538-4357/ac300a},
archivePrefix = {arXiv},
       eprint = {2110.06431},
 primaryClass = {astro-ph.SR},
       adsurl = {https://ui.adsabs.harvard.edu/abs/2021ApJ...923..177S}
}

@ARTICLE{Soubiran2024,
       author = {{Soubiran}, C. and {Creevey}, O.~L. and {Lagarde}, N. and {Brouillet}, N. and {Jofr{\'e}}, P. and {Casamiquela}, L. and {Heiter}, U. and {Aguilera-G{\'o}mez}, C. and {Vitali}, S. and {Worley}, C. and {de Brito Silva}, D.},
        title = "{Gaia FGK benchmark stars: Fundamental T$_{eff}$ and log g of the third version}",
      journal = {\aap},
         year = 2024,
        month = feb,
       volume = {682},
          eid = {A145},
        pages = {A145},
          doi = {10.1051/0004-6361/202347136},
archivePrefix = {arXiv},
       eprint = {2310.11302},
 primaryClass = {astro-ph.SR},
       adsurl = {https://ui.adsabs.harvard.edu/abs/2024A&A...682A.145S}
}

@INPROCEEDINGS{BAWLAS,
       author = {{Hayes}, Christian and {Masseron}, Thomas and {Sobeck}, Jennifer and {Garcia-Hernandez}, D.~A. and {Allende Prieto}, Carlos and {Beaton}, Rachael and {Cunha}, Katia and {Hasselquist}, Sten and {Holtzman}, Jon and {Jonsson}, Henrik and {Majewski}, Steven and {Shetrone}, Matthew and {Smith}, Verne and {Almeida}, Andres},
        title = "{BAWLAS: a Catalog of Chemical abundances for Weak and Blended Elements in APOGEE Spectra}",
    booktitle = {American Astronomical Society Meeting Abstracts \#241},
         year = 2023,
       series = {American Astronomical Society Meeting Abstracts},
       volume = {241},
        month = jan,
          eid = {401.07},
        pages = {401.07},
       adsurl = {https://ui.adsabs.harvard.edu/abs/2023AAS...24140107H}
}

@ARTICLE{Boesgaard1987,
       author = {{Boesgaard}, Ann Merchant},
        title = "{Lithium and rotation in the Hyades F dwarfs.}",
      journal = {\pasp},
         year = 1987,
        month = oct,
       volume = {99},
        pages = {1067-1070},
          doi = {10.1086/132078},
       adsurl = {https://ui.adsabs.harvard.edu/abs/1987PASP...99.1067B}
}

@ARTICLE{Boesgaard1986,
       author = {{Boesgaard}, A.~M. and {Tripicco}, M.~J.},
        title = "{Lithium in Early F Dwarfs}",
      journal = {\apj},
         year = 1986,
        month = apr,
       volume = {303},
        pages = {724},
          doi = {10.1086/164120},
       adsurl = {https://ui.adsabs.harvard.edu/abs/1986ApJ...303..724B}
}

@ARTICLE{Hawkins2021,
       author = {{Nelson}, Tyler and {Ting}, Yuan-Sen and {Hawkins}, Keith and {Ji}, Alexander and {Kamdar}, Harshil and {El-Badry}, Kareem},
        title = "{Distant Relatives: The Chemical Homogeneity of Comoving Pairs Identified in Gaia}",
      journal = {\apj},
         year = 2021,
        month = nov,
       volume = {921},
       number = {2},
          eid = {118},
        pages = {118},
          doi = {10.3847/1538-4357/ac14be},
archivePrefix = {arXiv},
       eprint = {2104.12883},
 primaryClass = {astro-ph.SR},
       adsurl = {https://ui.adsabs.harvard.edu/abs/2021ApJ...921..118N}
}

@ARTICLE{Hawkins2020,
       author = {{Hawkins}, Keith and {Lucey}, Madeline and {Ting}, Yuan-Sen and {Ji}, Alexander and {Katzberg}, Dustin and {Thompson}, Megan and {El-Badry}, Kareem and {Teske}, Johanna and {Nelson}, Tyler and {Carrillo}, Andreia},
        title = "{Identical or fraternal twins? The chemical homogeneity of wide binaries from Gaia DR2}",
      journal = {\mnras},
         year = 2020,
        month = feb,
       volume = {492},
       number = {1},
        pages = {1164-1179},
          doi = {10.1093/mnras/stz3132},
archivePrefix = {arXiv},
       eprint = {1912.08895},
 primaryClass = {astro-ph.SR},
       adsurl = {https://ui.adsabs.harvard.edu/abs/2020MNRAS.492.1164H}
}

@ARTICLE{Yong2023,
       author = {{Yong}, David and {Liu}, Fan and {Ting}, Yuan-Sen and {Joyce}, Meridith and {Bitsch}, Bertram and {Dai}, Fei and {Dotter}, Aaron and {Karakas}, Amanda I. and {Murphy}, Michael T.},
        title = "{C3PO: towards a complete census of co-moving pairs of stars - I. High precision stellar parameters for 250 stars}",
      journal = {\mnras},
         year = 2023,
        month = dec,
       volume = {526},
       number = {2},
        pages = {2181-2195},
          doi = {10.1093/mnras/stad2679},
archivePrefix = {arXiv},
       eprint = {2309.01546},
 primaryClass = {astro-ph.SR},
       adsurl = {https://ui.adsabs.harvard.edu/abs/2023MNRAS.526.2181Y}
}

@INPROCEEDINGS{Labrie2019,
       author = {{Labrie}, Kathleen and {Anderson}, Kenneth and {C{\'a}rdenes}, Ricardo and {Simpson}, Chris and {Turner}, James E.~H.},
        title = "{DRAGONS - Data Reduction for Astronomy from Gemini Observatory North and South}",
    booktitle = {Astronomical Data Analysis Software and Systems XXVII},
         year = 2019,
       editor = {{Teuben}, Peter J. and {Pound}, Marc W. and {Thomas}, Brian A. and {Warner}, Elizabeth M.},
       series = {Astronomical Society of the Pacific Conference Series},
       volume = {523},
        month = oct,
        pages = {321},
       adsurl = {https://ui.adsabs.harvard.edu/abs/2019ASPC..523..321L}
}

@ARTICLE{Wallace2011,
       author = {{Wallace}, L. and {Hinkle}, K.~H. and {Livingston}, W.~C. and {Davis}, S.~P.},
        title = "{An Optical and Near-infrared (2958-9250 {\r{A}}) Solar Flux Atlas}",
      journal = {\apjs},
         year = 2011,
        month = jul,
       volume = {195},
       number = {1},
          eid = {6},
        pages = {6},
          doi = {10.1088/0067-0049/195/1/6},
       adsurl = {https://ui.adsabs.harvard.edu/abs/2011ApJS..195....6W}
}

@ARTICLE{Tull1995,
       author = {{Tull}, Robert G. and {MacQueen}, Phillip J. and {Sneden}, Christopher and {Lambert}, David L.},
        title = "{The High-Resolution Cross-Dispersed Echelle White Pupil Spectrometer of the McDonald Observatory 2.7-m Telescope}",
      journal = {\pasp},
         year = 1995,
        month = mar,
       volume = {107},
        pages = {251},
          doi = {10.1086/133548},
       adsurl = {https://ui.adsabs.harvard.edu/abs/1995PASP..107..251T}
}

@article{astropy_2013,
	author = {{Astropy Collaboration} and {Robitaille}, T.~P. and {Tollerud}, E.~J. and {Greenfield}, P. and {Droettboom}, M. and {Bray}, E. and {Aldcroft}, T. and {Davis}, M. and {Ginsburg}, A. and {Price-Whelan}, A.~M. and {Kerzendorf}, W.~E. and {Conley}, A. and {Crighton}, N. and {Barbary}, K. and {Muna}, D. and {Ferguson}, H. and {Grollier}, F. and {Parikh}, M.~M. and {Nair}, P.~H. and {Unther}, H.~M. and {Deil}, C. and {Woillez}, J. and {Conseil}, S. and {Kramer}, R. and {Turner}, J.~E.~H. and {Singer}, L. and {Fox}, R. and {Weaver}, B.~A. and {Zabalza}, V. and {Edwards}, Z.~I. and {Azalee Bostroem}, K. and {Burke}, D.~J. and {Casey}, A.~R. and {Crawford}, S.~M. and {Dencheva}, N. and {Ely}, J. and {Jenness}, T. and {Labrie}, K. and {Lim}, P.~L. and {Pierfederici}, F. and {Pontzen}, A. and {Ptak}, A. and {Refsdal}, B. and {Servillat}, M. and {Streicher}, O.},
	journal = {\aap},
	month = oct,
	pages = {A33},
	title = {{Astropy: A community Python package for astronomy}},
	volume = 558,
	year = 2013}

@article{astropy_2018,
	author = {{Astropy Collaboration} and {Price-Whelan}, A.~M. and {Sip{\H{o}}cz}, B.~M. and {G{\"u}nther}, H.~M. and {Lim}, P.~L. and {Crawford}, S.~M. and {Conseil}, S. and {Shupe}, D.~L. and {Craig}, M.~W. and {Dencheva}, N. and {Ginsburg}, A. and {Vand erPlas}, J.~T. and {Bradley}, L.~D. and {P{\'e}rez-Su{\'a}rez}, D. and {de Val-Borro}, M. and {Aldcroft}, T.~L. and {Cruz}, K.~L. and {Robitaille}, T.~P. and {Tollerud}, E.~J. and {Ardelean}, C. and {Babej}, T. and {Bach}, Y.~P. and {Bachetti}, M. and {Bakanov}, A.~V. and {Bamford}, S.~P. and {Barentsen}, G. and {Barmby}, P. and {Baumbach}, A. and {Berry}, K.~L. and {Biscani}, F. and {Boquien}, M. and {Bostroem}, K.~A. and {Bouma}, L.~G. and {Brammer}, G.~B. and {Bray}, E.~M. and {Breytenbach}, H. and {Buddelmeijer}, H. and {Burke}, D.~J. and {Calderone}, G. and {Cano Rodr{\'\i}guez}, J.~L. and {Cara}, M. and {Cardoso}, J.~V.~M. and {Cheedella}, S. and {Copin}, Y. and {Corrales}, L. and {Crichton}, D. and {D'Avella}, D. and {Deil}, C. and {Depagne}, {\'E}. and {Dietrich}, J.~P. and {Donath}, A. and {Droettboom}, M. and {Earl}, N. and {Erben}, T. and {Fabbro}, S. and {Ferreira}, L.~A. and {Finethy}, T. and {Fox}, R.~T. and {Garrison}, L.~H. and {Gibbons}, S.~L.~J. and {Goldstein}, D.~A. and {Gommers}, R. and {Greco}, J.~P. and {Greenfield}, P. and {Groener}, A.~M. and {Grollier}, F. and {Hagen}, A. and {Hirst}, P. and {Homeier}, D. and {Horton}, A.~J. and {Hosseinzadeh}, G. and {Hu}, L. and {Hunkeler}, J.~S. and {Ivezi{\'c}}, {\v{Z}}. and {Jain}, A. and {Jenness}, T. and {Kanarek}, G. and {Kendrew}, S. and {Kern}, N.~S. and {Kerzendorf}, W.~E. and {Khvalko}, A. and {King}, J. and {Kirkby}, D. and {Kulkarni}, A.~M. and {Kumar}, A. and {Lee}, A. and {Lenz}, D. and {Littlefair}, S.~P. and {Ma}, Z. and {Macleod}, D.~M. and {Mastropietro}, M. and {McCully}, C. and {Montagnac}, S. and {Morris}, B.~M. and {Mueller}, M. and {Mumford}, S.~J. and {Muna}, D. and {Murphy}, N.~A. and {Nelson}, S. and {Nguyen}, G.~H. and {Ninan}, J.~P. and {N{\"o}the}, M. and {Ogaz}, S. and {Oh}, S. and {Parejko}, J.~K. and {Parley}, N. and {Pascual}, S. and {Patil}, R. and {Patil}, A.~A. and {Plunkett}, A.~L. and {Prochaska}, J.~X. and {Rastogi}, T. and {Reddy Janga}, V. and {Sabater}, J. and {Sakurikar}, P. and {Seifert}, M. and {Sherbert}, L.~E. and {Sherwood-Taylor}, H. and {Shih}, A.~Y. and {Sick}, J. and {Silbiger}, M.~T. and {Singanamalla}, S. and {Singer}, L.~P. and {Sladen}, P.~H. and {Sooley}, K.~A. and {Sornarajah}, S. and {Streicher}, O. and {Teuben}, P. and {Thomas}, S.~W. and {Tremblay}, G.~R. and {Turner}, J.~E.~H. and {Terr{\'o}n}, V. and {van Kerkwijk}, M.~H. and {de la Vega}, A. and {Watkins}, L.~L. and {Weaver}, B.~A. and {Whitmore}, J.~B. and {Woillez}, J. and {Zabalza}, V. and {Astropy Contributors}},
	journal = {\aj},
	month = sep,
	number = {3},
	pages = {123},
	title = {{The Astropy Project: Building an Open-science Project and Status of the v2.0 Core Package}},
	volume = {156},
	year = 2018}

@article{astropy_2022,
	author = {{Astropy Collaboration} and {Price-Whelan}, Adrian M. and {Lim}, Pey Lian and {Earl}, Nicholas and {Starkman}, Nathaniel and {Bradley}, Larry and {Shupe}, David L. and {Patil}, Aarya A. and {Corrales}, Lia and {Brasseur}, C.~E. and {N{"o}the}, Maximilian and {Donath}, Axel and {Tollerud}, Erik and {Morris}, Brett M. and {Ginsburg}, Adam and {Vaher}, Eero and {Weaver}, Benjamin A. and {Tocknell}, James and {Jamieson}, William and {van Kerkwijk}, Marten H. and {Robitaille}, Thomas P. and {Merry}, Bruce and {Bachetti}, Matteo and {G{"u}nther}, H. Moritz and {Aldcroft}, Thomas L. and {Alvarado-Montes}, Jaime A. and {Archibald}, Anne M. and {B{'o}di}, Attila and {Bapat}, Shreyas and {Barentsen}, Geert and {Baz{'a}n}, Juanjo and {Biswas}, Manish and {Boquien}, M{'e}d{'e}ric and {Burke}, D.~J. and {Cara}, Daria and {Cara}, Mihai and {Conroy}, Kyle E. and {Conseil}, Simon and {Craig}, Matthew W. and {Cross}, Robert M. and {Cruz}, Kelle L. and {D'Eugenio}, Francesco and {Dencheva}, Nadia and {Devillepoix}, Hadrien A.~R. and {Dietrich}, J{"o}rg P. and {Eigenbrot}, Arthur Davis and {Erben}, Thomas and {Ferreira}, Leonardo and {Foreman-Mackey}, Daniel and {Fox}, Ryan and {Freij}, Nabil and {Garg}, Suyog and {Geda}, Robel and {Glattly}, Lauren and {Gondhalekar}, Yash and {Gordon}, Karl D. and {Grant}, David and {Greenfield}, Perry and {Groener}, Austen M. and {Guest}, Steve and {Gurovich}, Sebastian and {Handberg}, Rasmus and {Hart}, Akeem and {Hatfield-Dodds}, Zac and {Homeier}, Derek and {Hosseinzadeh}, Griffin and {Jenness}, Tim and {Jones}, Craig K. and {Joseph}, Prajwel and {Kalmbach}, J. Bryce and {Karamehmetoglu}, Emir and {Ka{l}uszy{'n}ski}, Miko{l}aj and {Kelley}, Michael S.~P. and {Kern}, Nicholas and {Kerzendorf}, Wolfgang E. and {Koch}, Eric W. and {Kulumani}, Shankar and {Lee}, Antony and {Ly}, Chun and {Ma}, Zhiyuan and {MacBride}, Conor and {Maljaars}, Jakob M. and {Muna}, Demitri and {Murphy}, N.~A. and {Norman}, Henrik and {O'Steen}, Richard and {Oman}, Kyle A. and {Pacifici}, Camilla and {Pascual}, Sergio and {Pascual-Granado}, J. and {Patil}, Rohit R. and {Perren}, Gabriel I. and {Pickering}, Timothy E. and {Rastogi}, Tanuj and {Roulston}, Benjamin R. and {Ryan}, Daniel F. and {Rykoff}, Eli S. and {Sabater}, Jose and {Sakurikar}, Parikshit and {Salgado}, Jes{'u}s and {Sanghi}, Aniket and {Saunders}, Nicholas and {Savchenko}, Volodymyr and {Schwardt}, Ludwig and {Seifert-Eckert}, Michael and {Shih}, Albert Y. and {Jain}, Anany Shrey and {Shukla}, Gyanendra and {Sick}, Jonathan and {Simpson}, Chris and {Singanamalla}, Sudheesh and {Singer}, Leo P. and {Singhal}, Jaladh and {Sinha}, Manodeep and {Sip{H{o}}cz}, Brigitta M. and {Spitler}, Lee R. and {Stansby}, David and {Streicher}, Ole and {{{S}}umak}, Jani and {Swinbank}, John D. and {Taranu}, Dan S. and {Tewary}, Nikita and {Tremblay}, Grant R. and {Val-Borro}, Miguel de and {Van Kooten}, Samuel J. and {Vasovi{'c}}, Zlatan and {Verma}, Shresth and {de Miranda Cardoso}, Jos{'e} Vin{'i}cius and {Williams}, Peter K.~G. and {Wilson}, Tom J. and {Winkel}, Benjamin and {Wood-Vasey}, W.~M. and {Xue}, Rui and {Yoachim}, Peter and {Zhang}, Chen and {Zonca}, Andrea and {Astropy Project Contributors}},
	journal = {\apj},
	month = aug,
	number = {2},
	pages = {167},
	title = {{The Astropy Project: Sustaining and Growing a Community-oriented Open-source Project and the Latest Major Release (v5.0) of the Core Package}},
	volume = {935},
	year = 2022}

@article{Buchner_2021_ultranest,
	author = {{Buchner}, Johannes},
	journal = {The Journal of Open Source Software},
	month = apr,
	number = {60},
	pages = {3001},
	title = {{UltraNest - a robust, general purpose Bayesian inference engine}},
	volume = {6},
	year = 2021}

@article{Caldwell_2020_spoc,
	author = {{Caldwell}, Douglas A. and {Tenenbaum}, Peter and {Twicken}, Joseph D. and {Jenkins}, Jon M. and {Ting}, Eric and {Smith}, Jeffrey C. and {Hedges}, Christina and {Fausnaugh}, Michael M. and {Rose}, Mark and {Burke}, Christopher},
	journal = {Research Notes of the American Astronomical Society},
	month = nov,
	number = {11},
	pages = {201},
	title = {{TESS Science Processing Operations Center FFI Target List Products}},
	volume = {4},
	year = 2020}

@article{Compton_2018_keplerdwarfs,
	author = {{Compton}, D.~L. and {Bedding}, T.~R. and {Ball}, W.~H. and {Stello}, D. and {Huber}, D. and {White}, T.~R. and {Kjeldsen}, H.},
	journal = {\mnras},
	month = oct,
	number = {4},
	pages = {4416-4431},
	title = {{Surface correction of main-sequence solar-like oscillators with the Kepler LEGACY sample}},
	volume = {479},
	year = 2018}

@techreport{Cutri_2013_allwise,
	author = {{Cutri}, R.~M. and {Wright}, E.~L. and {Conrow}, T. and {Fowler}, J.~W. and {Eisenhardt}, P.~R.~M. and {Grillmair}, C. and {Kirkpatrick}, J.~D. and {Masci}, F. and {McCallon}, H.~L. and {Wheelock}, S.~L. and {Fajardo-Acosta}, S. and {Yan}, L. and {Benford}, D. and {Harbut}, M. and {Jarrett}, T. and {Lake}, S. and {Leisawitz}, D. and {Ressler}, M.~E. and {Stanford}, S.~A. and {Tsai}, C.~W. and {Liu}, F. and {Helou}, G. and {Mainzer}, A. and {Gettings}, D. and {Gonzalez}, A. and {Hoffman}, D. and {Marsh}, K.~A. and {Padgett}, D. and {Skrutskie}, M.~F. and {Beck}, R.~P. and {Papin}, M. and {Wittman}, M.},
	month = nov,
	title = {{Explanatory Supplement to the AllWISE Data Release Products}},
	year = 2013}

@article{Dotter_2016_MISTisochrones,
	author = {{Dotter}, Aaron},
	journal = {\apjs},
	month = jan,
	number = {1},
	pages = {8},
	title = {{MESA Isochrones and Stellar Tracks (MIST) 0: Methods for the Construction of Stellar Isochrones}},
	volume = {222},
	year = 2016}

@article{Eggleton_1983_rochelobe,
	author = {{Eggleton}, P.~P.},
	journal = {\apj},
	month = may,
	pages = {368-369},
	title = {{Aproximations to the radii of Roche lobes.}},
	volume = {268},
	year = 1983}

@article{Fetherolf_2025_rotation,
	author = {{Fetherolf}, Tara and {Gupta}, Arvind F. and {Newton}, Elisabeth R. and {Buccino}, Andrea P. and {Burt}, Jennifer A. and {Caballero}, Jos{\'e} A. and {Carrazco-Gaxiola}, Sebasti{\'a}n and {Vieytes}, Mariela C. and {Hinkel}, Natalie R. and {Mamajek}, Eric E.},
	journal = {\pasp},
	month = jul,
	number = {7},
	pages = {074205},
	title = {{HWO Target Stars and Systems: Activity and Rotation Catalog (ARC) of Potential Target Stars for the Habitable Worlds Observatory}},
	volume = {138},
	year = 2026}

@article{Izmailov_2019_orbits,
	author = {{Izmailov}, I.~S.},
	journal = {Astronomy Letters},
	month = jan,
	number = {1},
	pages = {30-38},
	title = {{The Orbits of 451 Wide Visual Double Stars}},
	volume = {45},
	year = 2019}
\bibliographystyle{aasjournalv7}

\end{document}